\def\ANON{0} 
\def\ARXIV{1} 
\newcommand{\FIGWIDTH}{0.8} 

\documentclass[runningheads]{llncs}

\usepackage[T1]{fontenc}
\usepackage{amsmath}
\usepackage{amssymb}
\usepackage{graphicx}
\usepackage{url}
\usepackage{booktabs,dcolumn}
\usepackage{placeins}
\usepackage{tikz}
\usetikzlibrary{patterns,arrows.meta}
\usetikzlibrary{decorations.pathreplacing,arrows.meta}

\ifnum\ARXIV=1
    \usepackage{eso-pic}
    \AddToShipoutPictureFG{%
        \AtPageLowerLeft{%
            \raisebox{2cm}{%
                \makebox[\paperwidth][c]{%
                    \footnotesize
                    Accepted author manuscript,
                    Financial Cryptography and Data Security (FC 2027).
                }%
            }%
        }%
    }
\fi

\ifnum\ARXIV=1
    \usepackage[hidelinks]{hyperref}
    \usepackage{orcidlink}
    \newcommand{\authororcid}[1]{\,\orcidlink{#1}}
\else
    \newcommand{\authororcid}[1]{}
\fi

\begin{document}
\title{Sybil-Proof Allocation Mechanisms for Block-Production Rights: Participation, Concentration, and MEV Capture}
\titlerunning{Sybil-Proof Allocation Mechanisms for Block-Production Rights}

\ifnum\ANON=1
    \author{Anonymous Authors}
    \authorrunning{Anonymous Authors}
    \institute{}
\else
    \author{
        Yanzhen Li\authororcid{0009-0003-2549-4756}
        \and
        Zining Wang\authororcid{0009-0003-6906-431X}
        \and
        John Cartlidge\authororcid{0000-0002-3143-6355}
    }
    \authorrunning{Li et al.}
    \institute{
    School of Engineering Mathematics and Technology\\
    University of Bristol, Bristol, United Kingdom\\
    \email{\{yanzhen.li,zining.wang,john.cartlidge\}@bristol.ac.uk}
    }
\fi

\maketitle

\begin{abstract}
In permissionless markets for block-production rights,
allocation and payment rules shape participation,
concentration, and protocol capture of maximal
extractable value (MEV).
The ability of actors to bid through multiple identities
introduces an additional design constraint.
We study a two-parameter family of contests to
characterize which mechanisms are Sybil-proof and
what equilibrium outcomes they induce.
Each identity's winning probability is proportional
to its bid raised to a power $\alpha\geq1$.
The winner pays its bid in full, while each loser
pays a fraction $\kappa\in[0,1]$ of its bid.
We prove that Sybil-proofness holds exactly when
$\kappa\geq2^{1/\alpha}-1$.
In this region, every portfolio is weakly dominated
by a score-equivalent single bid, allowing pure Nash
equilibria (PNEs) with false-name bidding to be reduced
to outcome-equivalent actor-level single-bid equilibria.
Except under standard proportional all-pay Tullock,
Sybil-proof designs exhibit lumpy entry: any positive
best response requires a minimum allocation share,
imposing a finite equilibrium participation ceiling.
For any candidate active set with heterogeneous values, 
testing for a PNE reduces to one scalar normalization 
equation plus explicit outsider-entry tests.
We define MEV capture as protocol revenue divided by
expected allocated execution value. At fixed mechanism
parameters and active population size, equal active
values jointly minimize concentration and maximize capture.
Full capture occurs exactly when every active actor
receives the break-even minimum share.
Under equal values, broader participation at fixed
mechanism parameters raises capture and lowers
concentration, whereas stronger extraction at a fixed
population raises capture but tightens the conditions
for participation.
Sybil-proofness therefore leaves a continuum of finite-market
designs, but standard Tullock alone has unbounded participation
capacity and also minimizes equilibrium allocation concentration
for a given value profile.
\end{abstract}

\section{Introduction}
\label{sec:introduction}
Blockchains repeatedly allocate economically valuable rights over block
production and execution. The allocation and payment rules shape which
actors remain competitive, how execution control is distributed, and how
much execution value reaches the protocol. 
These questions are especially salient in Ethereum's evolving block-production architecture~\cite{NeuderEtAl2024}. 
Proposer--builder separation delegates block construction to specialized
builders~\cite{Buterin2021PBS}, but heterogeneity in builder rewards and
capabilities can still concentrate block production
~\cite{BahraniEtAl2024,OzEtAl2024}.
Attester--Proposer Separation (APS) would
further separate execution proposal rights from validators' other consensus
duties~\cite{DrakeNeuder2023,BurianCrapis2024EA}. How these rights are allocated therefore bears directly on actor-level
decentralization~\cite{PaiResnick2024} and protocol capture of maximal
extractable value (MEV)~\cite{BurianEtAl2024}, particularly when execution values are heterogeneous.
Similar design questions arise in rollup markets,
where slot-specific sequencing rights have been
proposed for sale~\cite{bunzEspressoMarket}
and auctions for preferential transaction-ordering
rights have exhibited substantial
concentration~\cite{messias2025timeboost}.

Permissionlessness adds a further constraint. When identities are cheap to
create and hard to verify, an economic actor may participate through
multiple identities to improve its outcome, making robustness to false-name
manipulation essential~\cite{PanEtAl2024}.
Two familiar benchmarks frame this design problem: the winner-take-all
first-price auction, a natural Sybil-proof benchmark
~\cite{PanEtAl2024,NeuderEtAl2024}, and the standard proportional all-pay
Tullock contest, which is Sybil-proof and can sustain multiple active
participants~\cite{GarimidiEtAl2025}.

These benchmarks nevertheless lead to very different economic outcomes.
In block-space allocation, winner-take-all can generate higher protocol
revenue and a more accurate MEV oracle, whereas proportional all-pay can
trade some of that revenue for a more dispersed allocation
~\cite{NeuderEtAl2024}.
Intermediate rules can materially shift this balance
~\cite{LiWang2026}.
A natural design objective is to increase protocol
capture while sustaining broad participation and
limiting allocation concentration.
This raises the question of which intermediate mechanisms
remain Sybil-proof and what equilibrium outcomes they induce.

To address this question, we study a two-parameter family
of partial-all-pay power contests that connects these
benchmarks while allowing allocation decisiveness and
loser payments to vary separately.
Each identity's winning probability is proportional
to its bid raised to the power $\alpha\geq1$, with
larger $\alpha$ more strongly favoring higher bids.
The winning identity pays its bid in full, while
each losing identity pays a fraction $\kappa\in[0,1]$
of its own bid. We refer to $\alpha$ as allocation
decisiveness and $\kappa$ as the loser forfeiture rate.
Standard proportional all-pay Tullock is $(\alpha,\kappa)=(1,1)$, whereas deterministic first-price allocation is approached as $\alpha\to\infty$ and $\kappa\to0$. 
We first identify the exact Sybil-proof region against arbitrary finite
false-name portfolios.
We then characterize equilibrium participation, concentration, and MEV capture. 
Code to reproduce the numerical results is available online.\footnote{\url{https://github.com/Yanzhen-Li/Sybil-Proof-Allocation-Mechanisms}}

\subsection{Summary of Results}
\paragraph{Sybil-proofness (Section~\ref{sec:sybil-frontier}).}
We first characterize the exact Sybil-proof region of the $(\alpha,\kappa)$ design space against arbitrary finite false-name portfolios.
Sybil-proofness holds exactly when $\kappa\geq2^{1/\alpha}-1$.
Equivalently, every portfolio is weakly dominated by its
score-equivalent single bid, uniformly over actor private values and opponents' bids.
In the safe region, false names are therefore strategically redundant: any pure Nash equilibrium (PNE) in the false-name game can be compressed to an actor-level single-bid PNE without changing actor-level outcomes. Below the frontier, an equal-binary portfolio beats the globally best finite single bid for
a suitable finite value and external score. 

\paragraph{Participation and equilibrium (Section~\ref{sec:real-participation}).}
We next characterize exact global best responses. 
For $\alpha>1$ and $\kappa>0$, every positive global best response
must obtain at least the minimum sustainable allocation share $    q_*(\alpha,\kappa)
    =
    \frac{\kappa(\alpha-1)}
         {1+\kappa(\alpha-1)}$.
Entry is therefore lumpy: a best response jumps from exit to a
strictly positive share rather than entering continuously from zero.
Since active shares sum to one, this immediately yields the finite
support ceiling $m\le\lfloor 1/q_*\rfloor$, which is exact for
equal-value all-active equilibria. 
For heterogeneous values, we give a complete fixed-support
characterization. For any candidate active set, equilibrium reduces
to one scalar normalization equation together with explicit
outsider-entry tests, and each support admits at most one PNE
candidate. Global equilibrium, however, need not be unique and need
not exist. In a three-actor slice, increasing the third actor's value
moves the game from a two-active equilibrium, through an intermediate
no-PNE region, to full participation. 

\paragraph{Concentration and value capture (Section~\ref{subsec:concentration}).}
The minimum-share requirement constrains both participation
breadth and within-support concentration. We derive sharp
Herfindahl--Hirschman Index (HHI) bounds and an upper bound
on active-value heterogeneity.
We quantify the local amplification of value heterogeneity
into concentration and show that increasing either allocation
decisiveness or loser forfeiture raises concentration along
strict fixed-support PNE branches with heterogeneous active values.
We define MEV capture as protocol revenue divided by expected
allocated execution value. Higher-value active actors receive
larger shares but have lower local capture rates.
At fixed mechanism parameters and active population size,
equal active values jointly minimize concentration and
maximize capture. Full capture occurs exactly when all
active shares equal the break-even minimum $q_*$, but need
not imply first-best revenue.

\paragraph{Finite-market design (Section~\ref{subsec:finite-market}).}
For feasible equal-value populations, broader participation
at fixed mechanism parameters raises capture while lowering
concentration, whereas stronger extraction at fixed
population raises capture by consuming participation slack.
At matched participation and concentration, non-Tullock
Sybil-proof designs can deliver substantial capture gains
in small markets, but these gains are bounded by $1/m$.
Within this family, standard Tullock $(\alpha,\kappa)=(1,1)$
is the unique Sybil-proof mechanism with no finite uniform
participation ceiling. It also minimizes equilibrium HHI
across Sybil-proof mechanisms at any given positive finite
value profile, even when their active supports differ.
\subsection{Related Work}
\label{sec:related-work}

\paragraph{Sybil-proof mechanism design.}
Classical false-name work studies truthful reporting in auctions and
procurement~\cite{YokooEtAl2004,SuyamaYokoo2004,IwasakiEtAl2007}.
Pan et al.~\cite{PanEtAl2024} characterize the second-price auction
under Sybil-proofness, dominant-strategy incentive compatibility, and
additional implementation axioms.
Garimidi et al.~\cite{GarimidiEtAl2026} study non-winner-take-all procurement and Sybil robustness. They separately analyze a
paid-as-bid mechanism that provides ex-post safety but is not
Sybil-proof.
Chitra et al.~\cite{chitra2025sybil} study how partial
slashing rules affect incentives for stake splitting
in restaking networks, showing that different rules
deter different types of Sybil attacks.
We study equilibrium bidding for allocation rights under power allocation
and partial forfeiture, without imposing incentive compatibility.

\paragraph{Tullock contests.}
Tullock contests have classical foundations~\cite{Tullock1980,Skaperdas1996,Konrad2009}. 
Cornes and Hartley
\cite{CornesHartley2005} use share functions to analyze asymmetric
contest equilibria. Elkind et al.~\cite{ElkindEtAl2024}
study best-response dynamics with convex costs, while He et al.~\cite{HeEtAl2024} study
equilibrium computation with heterogeneous production elasticities,
accounting for discontinuous participation and active-set selection.
Arnosti and Weinberg~\cite{arnosti2022bitcoin}
study Bitcoin mining concentration in an all-pay power
contest, corresponding to our single-bid model with
$\kappa=1$ after rescaling payoffs.
They establish equilibrium uniqueness for $\alpha=1$
and a minimum active reward share of $1-1/\alpha$
for $\alpha>1$.
Payment-side variants include reimbursements
\cite{MatrosArmanios2009} and separately chosen
all-pay and winner-pay investments~\cite{Lagerlof2020}. Garimidi et al.~\cite{GarimidiEtAl2025}
connect probabilistic all-pay allocation, multiple active participants, and
Sybil robustness to blockchain applications. 
Halaburda~\cite{halaburda2025impossibility} uses
generalized Tullock contests to explain how reward
heterogeneity and contest decisiveness amplify
execution concentration in permissionless blockchains. Our setting extends the proportional all-pay benchmark by varying
allocation decisiveness and loser forfeiture separately, and studies
Sybil-proof equilibrium participation.

\paragraph{Execution-right markets.}
Execution Tickets~\cite{DrakeNeuder2023} and
Execution Auctions~\cite{BurianCrapis2024EA}
are proposed implementations of APS.
Burian et al.~\cite{BurianEtAl2024} show that fixed-supply
Execution Tickets fully capture MEV with homogeneous, risk-neutral
buyers and no capital costs, while financial frictions and heterogeneity
reduce capture and can concentrate ticket ownership.
Pai and Resnick~\cite{PaiResnick2024}
show how resale market
power can amplify centralization in a two-stage Execution Auction model.
Stichler
~\cite{Stichler2025} compares Execution Ticket designs involving supply, pricing,
lookahead, expiry, refunds, and resale through agent-based simulations.
Neuder et al.~\cite{NeuderEtAl2024} 
study fixed-price, unlimited ticket
sales as a proportional all-pay Tullock contest and ask whether another
Sybil-proof mechanism can dominate it in both revenue and fairness. Through  empirical game-theoretic analysis, Li and Wang~\cite{LiWang2026} study the fairness--revenue trade-offs over a broad parameter space of an infinite-supply Execution-Ticket
design, without restricting analysis to the Sybil-proof region. 
Building on this, we first characterize the
Sybil-proof parameter region and then study participation,
concentration, and protocol capture within it.
\section{Model}
\label{sec:model}
We consider a protocol that allocates one indivisible
right among a finite set $N$ of risk-neutral economic
actors. Our motivating setting is a market for
block-production rights, where the protocol captures
MEV through payments for these rights.
\footnote{The subsequent use of
collected payments, such as burning execution-ticket
proceeds~\cite{DrakeNeuder2023} or distributing
sequencing-auction revenue among rollups~\cite{bunzEspressoMarket},
is outside the scope of our model.}
Actor $i$ has a
finite value $v_i\geq0$ for obtaining the right,
before accounting for payments to the allocation
mechanism. In this setting, we interpret $v_i$ as
the expected MEV obtainable by actor $i$ from
exercising the right.
An actor may control multiple identities and 
submit a finite
portfolio $Y_i=(y_{i1},\ldots,y_{im_i})$ with $y_{ik}\geq0$ of nonnegative bids. Let $\mathbf Y = (Y_i)_{i\in N}$ denote the profile of actor portfolios, and let $\mathbf Y_{-i}$ denote the portfolios submitted by actors other than $i$.
Actor $i$ receives
value $v_i$ if any of its identities wins and bears the payments of all
identities it controls. 

We study power allocation with partial all-pay payments. For a nonzero
bid profile, identity $(i,k)$ wins with probability
\begin{equation}
  x_{ik}(\mathbf Y)
  =
  \frac{y_{ik}^{\alpha}}
  {\sum_{j\in N}\sum_{\ell=1}^{m_j}y_{j\ell}^{\alpha}}
  \label{eq:identity-allocation}
\end{equation}
whenever at least one bid is positive. If all bids are zero, the right remains
unallocated. The allocation decisiveness parameter $\alpha\geq1$ controls how sharply the mechanism favors higher bids.

To interpolate between all-pay and winner-pay payments, we let a losing identity forfeit a fraction $\kappa\in[0,1]$ of its bid, while the winner pays in full.
Thus, the realized payment of identity $(i,k)$ is
\begin{align}
p_{ik}
= 
\begin{cases}
y_{ik}, & \text{if identity $(i,k)$ wins},\\
\kappa y_{ik}, & \text{otherwise},
\end{cases}
\end{align}
Its expected payment is therefore
$[\kappa+(1-\kappa)x_{ik}]y_{ik}$. The endpoints $\kappa=1$ and
$\kappa=0$ are respectively all-pay and winner-pay. Standard Tullock contest corresponds to $(\alpha,\kappa)=(1,1)$. As $\alpha\to\infty$ and $\kappa\to0$, the mechanism
approaches a deterministic first-price auction. We restrict attention to $\alpha\geq1$: no $\kappa\in[0,1]$ yields
a Sybil-proof mechanism when $0<\alpha<1$.
For $\alpha>1$, pooling two positive
bids under one identity increases their joint score, creating a potential merger incentive.  We study participation by
independently optimizing actors, leaving coalition formation outside
our scope.

Define actor $i$'s score, total nominal bid, and score-weighted bid moment by
\begin{equation}
  W_i=\sum_k y_{ik}^{\alpha},
  \qquad
  B_i=\sum_k y_{ik},
  \qquad
  H_i=\sum_k y_{ik}^{\alpha+1}.
  \label{eq:actor-statistics}
\end{equation}
Let $T=\sum_jW_j$ denote the total score and $Z_i=\sum_{j\ne i}W_j$ the aggregate score of actor $i$'s opponents. For $T>0$, actor $i$
receives allocation share $x_i(\mathbf{Y})=\frac{W_i}{T}$, and has expected payment $P_i(\mathbf{Y})=\kappa B_i+(1-\kappa)\frac{H_i}{T}$,
so its utility is $U_i(Y_i,\mathbf Y_{-i};v_i)=v_ix_i(\mathbf Y)-P_i(\mathbf Y)$. 
For fixed $Y_i$, opponents' portfolios affect this utility only
through the external score $Z_i$. We therefore write $u_i(Y_i;v_i,Z_i)
:=
U_i(Y_i,\mathbf Y_{-i};v_i)$ whenever $\mathbf Y_{-i}$ induces external score $Z_i$.

We next ask whether an actor can improve its payoff by bidding through
multiple identities rather than a single identity. 
Let $G^F$ denote the false-name game defined above, in which each actor
may submit an arbitrary finite bid portfolio.
Let $G^1$ denote its single-bid restriction, in which each actor
selects one bid $b_i\geq0$.
Write $\mathbf b=(b_i)_{i\in N}$ for a single-bid profile and
$\mathbf b_{-i}=(b_j)_{j\ne i}$ for actor $i$'s opponents' bids.
We identify a single bid $b_i$ with the singleton portfolio $(b_i)$,
so that $U_i(b_i,\mathbf Y_{-i};v_i)$ denotes the utility from
submitting portfolio $(b_i)$.

\begin{definition}[Sybil-proofness]
\label{def:sybil-proofness}
The mechanism is Sybil-proof if, for every finite actor set $N$, every actor $i\in N$, every value $v_i\geq 0 $, and every finite portfolio $Y_i$, there exists a single bid $b_i\geq 0$ such that 
\begin{align}
U_i(b_i,\mathbf{Y}_{-i};v_i)\geq U_i(Y_i,\mathbf{Y}_{-i};v_i) 
  \label{eq:sybil-proof-definition}
\end{align}
for every opponents' portfolio profile $\mathbf{Y}_{-i}$.
The dominating bid may depend on $v_i$ and $Y_i$, but not on $\mathbf{Y}_{-i}$. 
\end{definition}
For equilibrium analysis, values are common knowledge.
A PNE is a strategy profile
in which no actor can increase its expected utility
by unilaterally changing its strategy: a single bid
in $G^1$ or an entire bid portfolio in $G^F$.
Throughout, we abstract from budget constraints,
capital costs, and resale.\footnote{
Our focus is on monetary markets for execution rights,
such as execution proposal rights under APS and
sequencing rights in rollups, where partial payments
can be implemented via bid escrow and refunds~\cite{NeuderEtAl2024,bunzEspressoMarket}.
Analogous payoff structures could arise in PoW and
PoS contests by compensating losers for a fraction
$1-\kappa$ of their mining expenditures or staking
opportunity costs, respectively.
Such implementations would require suitable cost and
allocation assumptions, as well as verifiable costs,
and compensation would constitute protocol expenditure
rather than revenue.}
\section{The Exact Sybil-Proof Frontier}
\label{sec:sybil-frontier}
\label{sec:strategic-consequences}
We characterize Sybil-proofness through a score-preserving single-bid comparator. For any finite portfolio $Y_i$, define its score-equivalent single bid by
\begin{equation}
  c(Y_i):=W_i^{1/\alpha}.
  \label{eq:score-equivalent-bid}
\end{equation}
The portfolio $Y_i$ and the singleton $c(Y_i)$ have exactly the same total winning
probability against every external score $Z_i$. 
\begin{definition}[Uniform score-preserving compression]
\label{def:uniform-compression}
The mechanism admits \emph{uniform score-preserving compression} if,
for every finite actor set $N$, every $i\in N$, every value $v_i\ge0$,
every finite nonnegative portfolio $Y_i$, and every opponents' portfolio
profile $\mathbf Y_{-i}$,
\begin{equation}
\label{eq:uniform-compression}
U_i(c(Y_i),\mathbf Y_{-i};v_i)
\ge U_i(Y_i,\mathbf Y_{-i};v_i).
\end{equation}
\end{definition}
For fixed mechanism parameters, $c(Y_i)$ depends only on $Y_i$. Thus uniform compression
implies Sybil-proofness by choosing $b_i=c(Y_i)$. The following proposition gives the exact threshold for this property.

\begin{proposition}[Compression threshold]
  \label{prop:same-score-frontier}
 Fix $\alpha\ge1$ and $\kappa\in[0,1]$. The mechanism admits uniform
score-preserving compression if and only if
  \begin{equation}
    \kappa\geq2^{1/\alpha}-1.
    \label{eq:same-score-frontier}
  \end{equation}
\end{proposition}

\begin{proof}[Sketch]
Compression preserves allocation and payment for portfolios with at
most one positive bid. Otherwise, fix actor $i$ and write
$c_i=c(Y_i)$. Equal winning probabilities give
\begin{align}
U_i(c_i,\mathbf Y_{-i};v_i)
-U_i(Y_i,\mathbf Y_{-i};v_i)=
\kappa(B_i-c_i)
-(1-\kappa)\frac{c_iW_i-H_i}{Z_i+W_i}.
\label{eq:payment-gap}
\end{align}
Since $B_i\geq c_i$ and $H_i\leq c_iW_i$, the gap is nondecreasing in $Z_i$ and is therefore minimized at $Z_i=0$. At this worst case, a score-preserving equal-binary portfolio gives the necessary bound $\kappa\geq 2^{1/\alpha}-1$ for uniform compression.
Appendix~\ref{app:sybil-frontier} proves that the same condition is sufficient for every
finite portfolio, including the endpoint and equality cases. \qed
\end{proof}

Proposition~\ref{prop:same-score-frontier} gives sufficiency for
Sybil-proofness, but failure of uniform score-preserving compression alone does not establish necessity: another single bid may still dominate the portfolio. We therefore construct, below the
threshold, an equal-binary portfolio that beats the globally best
single bid.

For fixed $\alpha\ge1$ and $\kappa\in[0,1]$, put $r=1/\alpha$.
For an actor $i$ facing external score $Z_i=1$, the single bid
that gives it winning probability $q\in[0,1)$ is 
\begin{equation}
\label{eq:single-bid-share}
b(q)=\left(\frac{q}{1-q}\right)^r.
\end{equation}
This map is a bijection from $[0,1)$ onto $[0,\infty)$,
so optimizing over $q$ is equivalent to optimizing over all
finite nonnegative single bids. The expected payment is 
\begin{align}
C(q)=b(q)[\kappa+(1-\kappa)q],
\label{eq:single-bid-cost}
\end{align}
and hence $u_i(b(q);v_i,1)=v_iq-C(q)$. For the single-bid problem, an interior optimum at share $q$ must satisfy the first-order condition $v=C'(q)$. Under this calibration,
the candidate's utility is $qC'(q)-C(q)$, while exit yields zero
utility. This expression changes sign at 
\begin{equation}
q_*=\frac{\kappa(1-r)}{r+\kappa(1-r)}=\frac{\kappa(\alpha-1)}
     {1+\kappa(\alpha-1)}.
     \label{eq:global-share-threshold}
\end{equation}
\begin{lemma}[Prescribed global single-bid optimum]
  \label{lem:prescribed-single-bid-optimum}
  Fix $\alpha\ge1$ and $\kappa\in[0,1]$.
  For every $q\in(q_*,1)$, the finite positive value $v=C'(q)$
  makes $q$ the unique global maximizer of $t\longmapsto C'(q)t-C(t)$ over $t\in[0,1)$.
\end{lemma}
Appendix~\ref{app:global-optimum-proof} proves the lemma from the global geometry of $C$.

\begin{proposition}[Equal-binary attack]
  \label{prop:equal-binary-standard-attack}
Fix $\alpha\ge1$ and $\kappa\in[0,1]$ with
$\kappa<2^{1/\alpha}-1$. There exist an actor $i$ in a finite actor set $N$,
a finite value $v_i>0$, an opponents' portfolio profile $\mathbf Y_{-i}$
with $Z_i>0$, and an equal two-identity portfolio $Y_i$ such that
\begin{align}
    U_i(Y_i,\mathbf Y_{-i};v_i)
>
\sup_{b_i\ge0}U_i(b_i,\mathbf Y_{-i};v_i).
\end{align}
In particular, the mechanism is not Sybil-proof.
\end{proposition}
\begin{proof}
Fix an opponents' profile inducing $Z_i=1$.
For a target share $q\in(0,1)$, let
$Y_i=\bigl(2^{-r}b(q),\,2^{-r}b(q)\bigr)$. It preserves the score of $b(q)$ and has
expected payment $
C_2(q)=b(q)\left[\kappa2^{1-r}+(1-\kappa)q2^{-r}\right]$.
A direct comparison gives $C_2(q)<C(q)$ if and only if $q>\bar q$, where 
\begin{equation}
  \bar q
  =
  \frac{\kappa(2^{1-r}-1)}
       {(1-\kappa)(1-2^{-r})},
  \label{eq:q-bar}
\end{equation}
and $\bar q<1$ exactly when $\kappa<2^r-1$. Choose
$q\in(\max\{q_*,\bar q\},1)$ and set $v_i=C'(q)$. By Lemma~\ref{lem:prescribed-single-bid-optimum}, $b(q)$ is the unique globally optimal single bid. The equal-binary
portfolio preserves allocation share $q$ and $q>\bar q$ implies
$C_2(q)<C(q)$,
\begin{equation}
  u_i(Y_i;v_i,1)
  =
  v_iq-C_2(q)
  >
  v_iq-C(q)
  =
  \sup_{b_i\ge0}u_i(b_i;v_i,1).
  \label{eq:strict-standard-sybil-gain}
\end{equation}
Thus $Y_i$ strictly beats every finite single bid. \qed
\end{proof}

\begin{theorem}[Exact Sybil frontier and uniform compression]
  \label{thm:standard-sybil-frontier}
  \label{thm:sybil-frontier}
  Fix $\alpha\geq1$ and $\kappa\in[0,1]$. The following are equivalent:
  \begin{enumerate}
\item the mechanism is Sybil-proof in the sense of
Definition~\ref{def:sybil-proofness};

\item the mechanism admits uniform score-preserving compression
in the sense of Definition~\ref{def:uniform-compression};
    \item the parameter condition
  \begin{equation}
    \kappa\geq2^{1/\alpha}-1.
    \label{eq:standard-sybil-frontier}
  \end{equation}
  \end{enumerate}
  Below this threshold, a finite equal two-identity portfolio at a finite
  value and fixed external score strictly exceeds the singleton supremum.
\end{theorem}

\begin{proof}
Proposition~\ref{prop:same-score-frontier} gives (3)$\Rightarrow$(2).
Choosing $b_i=c(Y_i)$ gives (2)$\Rightarrow$(1).
Proposition~\ref{prop:equal-binary-standard-attack} gives the moreover
claim and rules out (1) below the threshold, proving (1)$\Rightarrow$(3).
\end{proof}
The frontier shows that greater allocation decisiveness lowers the
minimum forfeiture rate required for Sybil-proofness, allowing larger
loser refunds.
\begin{corollary}[Reduction to the single-bid game]
  \label{cor:best-response-equivalence}
\label{cor:pure-equilibrium-compression}
\label{cor:single-bid-reduction}
  Suppose
  $\kappa\geq2^{1/\alpha}-1$.   
  For every actor $i$ with $v_i\geq0$ and every opponents' portfolio profile $\mathbf{Y}_{-i}$,
  \begin{equation}
    \sup_{Y_i\text{ finite}}U_i(Y_i,\mathbf{Y}_{-i};v_i)=\sup_{b_i\geq0}U_i(b_i,\mathbf{Y}_{-i};v_i).
    \label{eq:best-response-equivalence}
  \end{equation}
If $\alpha>1$ and $Z_i>0$, every best-response portfolio
contains at most one positive bid. 
Moreover, every PNE of $G^1$ is also a PNE of $G^F$,
and the two games have the same set of actor-level
equilibrium outcomes (allocations, expected payments,
and utilities).
\end{corollary}

The reduction follows from score-preserving compression. Appendix~A.5 gives the details. At the standard Tullock endpoint $(\alpha,\kappa)=(1,1)$, only each actor's total bid matters. Thus, throughout the Sybil-proof region, single-bid
analysis suffices to characterize actor-level best-response
shares and equilibrium outcomes in the false-name game.
\section{Participation and Heterogeneous Equilibrium}
\label{sec:real-participation}
We now characterize equilibrium behavior within the
Sybil-proof region $\kappa \ge 2^{1/\alpha}-1$, using the single-bid restriction
$G^1$ of $G^F$ as justified by Corollary~\ref{cor:single-bid-reduction}.
We focus on mechanisms with $\alpha>1$,
treating the standard Tullock endpoint $(\alpha,\kappa)=(1,1)$ separately.

\subsection{Exact Best Responses and Lumpy Entry}
\label{sec:exact-best-responses}
Fix an actor $i$ with finite value $v_i\ge0$ facing external score
$Z_i>0$, and define
$\theta_i={v_i}/{Z_i^{1/\alpha}}.$
Using the common maps $b(q)$ and $C(q)$ from
\eqref{eq:single-bid-share} and \eqref{eq:single-bid-cost},
implementing share $q\in[0,1)$ requires bid
$Z_i^{1/\alpha}b(q)$ and gives
$
u_i\!\left(Z_i^{1/\alpha}b(q);v_i,Z_i\right)
=
v_iq-Z_i^{1/\alpha}C(q)
=
Z_i^{1/\alpha}\bigl[\theta_iq-C(q)\bigr].
$
Hence the actor's best-response shares maximize
$\theta_iq-C(q)$ over $q\in[0,1)$.
For any positive share $q$, the normalized value at which
participation at $q$ breaks even with exit is $C(q)/q$.
The same threshold $q_*=\frac{\kappa(\alpha-1)}{1+\kappa(\alpha-1)}$ from \eqref{eq:global-share-threshold} uniquely minimizes this break-even requirement. Its minimum,
\begin{align}
    \Theta
:=
\min_{q\in(0,1)}\frac{C(q)}{q}
=
\frac{C(q_*)}{q_*}
=
C'(q_*)
=
\frac{\alpha}{\alpha-1}
[\kappa(\alpha-1)]^{1/\alpha}
\end{align}
is the normalized value threshold for positive entry.
These two thresholds yield the exact global best-response correspondence.
\begin{theorem}[Exact best-response correspondence]
\label{thm:exact-best-response}
Fix $\alpha>1$ and $\kappa\in[0,1]$ with
$\kappa\geq2^{1/\alpha}-1$. Consider an actor $i$ with finite value
$v_i\ge0$ facing external score $Z_i>0$.
The set of allocation shares induced by its global best
responses is
\begin{equation}
\label{eq:best-response-correspondence}
\mathrm{BR}_q(v_i,Z_i)=
\begin{cases}
\{0\}, & v_i<Z_i^{1/\alpha}\Theta,\\
\{0,q_*\}, & v_i=Z_i^{1/\alpha}\Theta,\\
\{q_+(v_i,Z_i)\}, & v_i>Z_i^{1/\alpha}\Theta,
\end{cases}
\end{equation}
where $q_+(v_i,Z_i)$ is the unique solution in $(q_*,1)$ of $C'(q_+)={v_i}/{Z_i^{1/\alpha}}.$
Every best-response share $q$ is implemented by bid
$b_i=Z_i^{1/\alpha}b(q)$.
\end{theorem}

\begin{proof}[Sketch]
A positive share $q$ weakly beats exit exactly when
$\theta_i\ge C(q)/q$.
Since $q_*$ uniquely minimizes $C(q)/q$ at value $\Theta$,
exit is uniquely optimal for $\theta_i<\Theta$, while at
$\theta_i=\Theta$ the only positive best response is $q_*$,
which ties with exit.
For $\theta_i>\Theta$, the bijection
$C':[q_*,1)\to[\Theta,\infty)$ yields a unique
$q^+>q_*$ satisfying $C'(q_+)=\theta_i$.
Lemma~\ref{lem:prescribed-single-bid-optimum} makes $q_+$
the unique global maximizer.
Appendices~\ref{app:entry-threshold-proof} and
\ref{app:br-scaling-proof} give the derivative calculations and
external-score scaling.
\end{proof}

Theorem~\ref{thm:exact-best-response}
makes entry lumpy:
as an actor's value crosses the entry threshold,
its best-response share jumps from zero to $q^*>0$,
with entry and exit tied at the threshold.
Consequently, every active actor in a nontrivial
PNE must receive at least $q^*$.

\subsection{Fixed-Support PNE Characterization}
We now assemble the individual best responses into equilibrium.
For a nonzero bid profile, let
$T=\sum_j b_j^\alpha$, $\tau=T^{1/\alpha}$, and
$x_i=b_i^\alpha/T$. 
An active actor faces
$Z_i=T(1-x_i)=\tau^\alpha(1-x_i)$.
By Theorem~\ref{thm:exact-best-response}, every active best response
has $x_i\in[q_*,1)$ and satisfies
$C'(x_i)=v_i/Z_i^{1/\alpha}$. Hence ${v_i}/{\tau}
=
\Phi_{\alpha,\kappa}(x_i)$, where
\begin{equation}
\Phi_{\alpha,\kappa}(x)
:=
(1-x)^{1/\alpha}C'(x)
=
\frac{\kappa+(1-\kappa)x[1+\alpha(1-x)]}
{\alpha x^{1-1/\alpha}(1-x)}.
  \label{eq:phi-definition}
\end{equation}
On $[q_*,1)$, $\Phi$ is strictly increasing
(Appendix~\ref{app:participation}). Write $\Phi_*=\Phi(q_*)$ and
$\Psi=\Phi^{-1}:[\Phi_*,\infty)\to[q_*,1)$.
Thus, for a given equilibrium scale $\tau$, every active share is
uniquely determined by
$x_i=\Psi(v_i/\tau)$.
For a candidate support $S$ with $|S|\geq2$,
the inverse-domain
condition is
$\tau\le\bar\tau_S:=(\min_{i\in S}v_i)/\Phi_*$.
For $0<\tau\leq\bar\tau_S$, define
  $F_S(\tau)=\sum_{i\in S}\Psi(v_i/\tau)$. 
\begin{theorem}[Fixed-support PNE characterization]
  \label{thm:fixed-support}
Fix $\alpha>1$ and $\kappa\in[0,1]$ with
$\kappa\geq2^{1/\alpha}-1$. Assume positive finite values and let
  $S\subseteq N$ with $|S|\geq2$. A PNE with active support exactly $S$
  exists if and only if the following conditions hold:
  \begin{enumerate}
    \item $F_S(\bar\tau_S)\le1$, so that $F_S(\tau)=1$ has a unique solution $\tau_S\in(0,\bar\tau_S]$.
    \item Every outsider satisfies $v_j\leq\tau_S\Theta$ for $j\notin S$.
  \end{enumerate}
When it exists, the PNE is unique within support $S$ and is given by $x_i=\Psi(v_i/\tau_S)$ and $b_i=\tau_Sx_i^{1/\alpha}$ for $i\in S$, with $b_j=0$ for $j\notin S$. It is strict exactly when $F_S(\bar\tau_S)<1$ and all outsider inequalities are strict.
\end{theorem}
\begin{proof}[Sketch]
For a fixed support $S$,
$\sum_{i\in S}x_i=1$ is equivalent to $F_S(\tau)=1$.
The function $F_S$ is continuous and strictly decreasing on
$(0,\bar\tau_S]$, with $F_S(\tau)\to|S|>1$ as $\tau\downarrow0$.
Hence a unique root exists exactly when
$F_S(\bar\tau_S)\le1$.
At this root, Theorem~\ref{thm:exact-best-response} makes every
active bid a global best response. An outsider $j$ faces external score $\tau_S^\alpha$, so zero is a best response exactly when
$v_j\le\tau_S\Theta$.
The unique root determines active shares and bids, giving
uniqueness within $S$; the stated strict inequalities characterize
strictness. Appendix~\ref{app:participation} gives the full proof.
\end{proof}

Thus, conditional on a support $S$, the equilibrium
problem reduces to one scalar normalization equation
together with explicit outsider-entry tests.
Fixed-support uniqueness does not guarantee global
existence or uniqueness of PNEs.
Lumpy entry can preclude equilibrium existence:
in a three-actor instance, the third actor may find
entry profitable against the two-actor candidate,
yet its value may be too low to sustain full
participation at equilibrium.
Appendix~\ref{app:three-actor} provides examples
of equilibrium multiplicity and nonexistence.

\begin{corollary}[Participation capacity]
  \label{cor:active-support-ceiling}
Fix $\alpha>1$ and $\kappa\in[0,1]$ with
$\kappa\geq2^{1/\alpha}-1$, and define
  \begin{equation}
M(\alpha,\kappa)
:= \left\lfloor \frac{1}{q_*} \right\rfloor
 = \left\lfloor 1+\frac{1}{\kappa(\alpha-1)} \right\rfloor .
\label{eq:active-support-ceiling}
\end{equation}

Any profile with $m\ge2$ active actors whose positive bids
are global best responses satisfies $m\le M(\alpha,\kappa)$. Moreover, an instance consisting of exactly $m\ge2$ actors with common
finite value $v>0$ admits a full-support PNE if and only if
$mq_*\le1$, equivalently $m\le M(\alpha,\kappa)$.
When it exists, this PNE is symmetric and unique within full
support, and is strict if and only if $mq_*<1$.
\end{corollary}

\begin{figure}[tbp]
\centering
\includegraphics[width=\FIGWIDTH\textwidth]{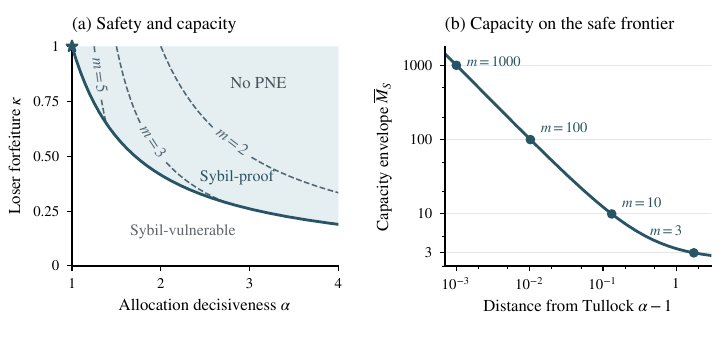}
\caption{Sybil-proofness and participation capacity.
(a) Shading denotes Sybil-proof designs above the solid frontier
$\kappa_S(\alpha)=2^{1/\alpha}-1$.
Dashed curves mark $mq_*=1$ for the labelled $m$;
within the shaded region, $m$-actor capacity lies on or below each curve.
The star marks Tullock; above the $m=2$ curve no positive-value PNE exists.
(b) Continuous capacity $\overline M_S$ along the minimum-safe frontier;
its floor is the exact equal-value all-active capacity.}
\label{fig:security-participation}
\end{figure}

For $\alpha>1$, combining Sybil-proofness with the
support ceiling gives
$\kappa_S(\alpha)\leq\kappa\leq1/[(m-1)(\alpha-1)]$,
where $\kappa_S(\alpha):=2^{1/\alpha}-1$.
Within the parameter domain, this condition is
necessary for a PNE with at least $m\geq2$ active actors
and sufficient for a full-support PNE in an equal-value
$m$-actor instance.
Fig.~\ref{fig:security-participation} illustrates how larger target populations
restrict feasible designs toward standard Tullock.
Appendix~\ref{app:participation} provides the boundary
calculations and scaling results.
\section{From Equilibrium to Protocol Outcomes}
\label{sec:protocol-outcomes}
\label{sec:market-structure}
\label{sec:execution-rights}
\label{sec:tullock-characterization}

\subsection{Concentration and Protocol Capture}
\label{subsec:concentration}
\label{subsec:capture}

We measure actor-level concentration using allocation
shares rather than economic rents, as the former directly
capture the distribution of block-production opportunities.
At a PNE with active support $S$ of size $m\geq2$, define actor-level concentration by
$\mathrm{HHI}(x)=\sum_{i\in S}x_i^2=1/m+\sum_{i\in S}(x_i-1/m)^2$, which separates participation from within-support
allocation inequality.

\begin{proposition}[Concentration and heterogeneity bounds]
\label{prop:heterogeneous-concentration}
Consider a PNE of a Sybil-proof mechanism with $\alpha>1$,
positive finite values, and active support $S$ of size $m\ge2$.
Then $mq_*\le1$ and
\begin{align}
  \frac1m
  \le \operatorname{HHI}(\mathbf x)
  &\le \frac1m+\frac{m-1}{m}(1-mq_*)^2.
  \label{eq:hhi-envelope}
\end{align}
The lower bound holds with equality if and only if
all active values are equal.
Moreover, writing $v_{\min}=\min_{i\in S}v_i$
and $v_{\max}=\max_{i\in S}v_i$, we have
\begin{align}
  \frac{v_{\max}}{v_{\min}}
  &\le \mathcal R_m(\alpha,\kappa)
  :=\frac{\Phi(1-(m-1)q_*)}{\Phi(q_*)}.
  \label{eq:heterogeneity-tolerance}
\end{align}
For every $m\ge2$ satisfying $mq_*\le1$, all bounds
are sharp in instances of exactly $m$ actors, with
both upper bounds attained simultaneously at allocation
shares $(1-(m-1)q_*,q_*,\ldots,q_*)$.
\end{proposition}

A larger $q^*$ can raise the concentration floor
$1/M(\alpha,\kappa)$ by reducing participation capacity,
even though it tightens the upper HHI bound at fixed $m$. This creates a tension between broad participation
and equality among active actors.

Beyond these bounds, define the sensitivity coefficient
$\beta(x):=\Phi(x)/\Phi'(x)$.
Near a strict PNE with equal active values, holding
outsider values fixed, let $\sigma_v^2$ denote the
population variance of active log values. Then
$\mathrm{HHI}(\mathbf{x})
=1/m+m\beta(1/m)^2\sigma_v^2
+o(\sigma_v^2)$.
Thus, $m\beta(1/m)^2$ quantifies the local amplification
of value heterogeneity into allocation concentration.
Standard Tullock has $\beta_T(x)=1-x$, whereas every
other Sybil-proof mechanism satisfies $\beta(x)>1-x$
on $[q_*,1)$. Hence, at a common strictly feasible
population size, standard Tullock minimizes local
heterogeneity amplification (Appendix~\ref{app:tullock-concentration}).
More generally, along strict fixed-support PNE branches
with fixed values, we have
$\partial_\alpha\mathrm{HHI}\geq0$ and
$\partial_\kappa\mathrm{HHI}\geq0$,
with strict inequalities under heterogeneous active
values. Thus, greater allocation decisiveness or
loser forfeiture increases concentration under
heterogeneity while maintaining support feasibility (Appendix~\ref{app:parameter-comparative-statics}).
We next ask how much of the execution value allocated by the mechanism
is captured by the protocol. 
For positive finite values and a nonzero single-identity bid profile
$\mathbf b$ with active support $S$, write
$P_i=[\kappa+(1-\kappa)x_i]b_i$
for actor $i$'s expected payment.
Define expected allocated execution value, protocol revenue, and capture by $V:=\sum_i x_i v_i$, $R:=\sum_i P_i$, and $\chi:=R/V$.
Thus, $V$ is the expected MEV obtainable under the allocation
rule, and $\chi$ measures MEV capture by the protocol.
We call $\chi=1$ full capture.
For each $i\in S$, define its local capture rate as
$\gamma_i:=P_i/(x_i v_i)$. Aggregate capture is therefore the allocated-value-weighted average of the local capture: $\chi=\sum_{i\in S}(x_i v_i/V)\gamma_i$. The following result characterizes these rates at equilibrium.

\begin{proposition}[Local capture and full capture]
\label{prop:local-capture}
Fix $\alpha>1$ and $\kappa\in[0,1]$ with
$\kappa\geq2^{1/\alpha}-1$.
Consider a PNE with 
positive finite values and  active support $S$ of size $m\ge2$.
For every $i\in S$, the local capture rate satisfies
\begin{equation}
 \gamma_i=\gamma(x_i),\qquad
 \gamma(x):=
 \frac{\alpha(1-x)[\kappa+(1-\kappa)x]}{\kappa+(1-\kappa)x[1+\alpha(1-x)]}.
 \label{eq:local-capture}
\end{equation}
For $0<x<1$, $\gamma'(x)<0$.
Hence, within the active support, higher-value actors receive larger
allocation shares and have lower local capture rates.
Let $\chi_m:=\gamma(1/m)$ denote the symmetric
$m$-actor capture rate.
Aggregate capture satisfies
\begin{align}
\chi
&\leq\left(
\frac{1}{\alpha(1-\operatorname{HHI}(\mathbf{x}))}
+\frac{1-\kappa}{1+\kappa(m-1)}
\right)^{-1}
\leq\chi_m.
\label{eq:aggregate-capture-bound}
\end{align}
Both inequalities hold with equality if and only if
all active values are equal.
Furthermore, $\chi=1$ if and only if $x_i=q_*$
for every $i\in S$. Full capture therefore requires
$mq_*=1$ and equal active values.
\end{proposition}

At fixed mechanism parameters and active population size,
the upper bound on capture decreases with HHI.
Equal active values thus jointly minimize concentration
and maximize capture, providing a natural benchmark for
the finite-market analysis below.
Full capture is a break-even equilibrium outcome in which
every active actor earns zero rent and the minimum-share
constraint is exactly saturated (Appendices~\ref{app:local-capture}--\ref{app:full-capture}).

Protocol capture measures the fraction of allocated
execution value collected by the protocol, but does
not account for value lost through the allocation
itself. Following the welfare benchmark for Tullock
contests~\cite{GarimidiEtAl2025}, let
$v^*:=\max_{i\in N}v_i$ denote the first-best
available execution value. Define allocative
efficiency and first-best-normalized revenue by
$\mathcal{E}:=V/v^*$ and $\rho:=R/v^*=\mathcal{E}\chi$.
Here, efficiency concerns the execution values
modeled in this paper rather than broader ecosystem
welfare. The revenue shortfall decomposes as
$1-\rho=(1-\mathcal{E})+\mathcal{E}(1-\chi)$,
separating allocative loss from retained actor rents.
In particular, full capture need not imply first-best
revenue, since actors with higher execution values
may remain inactive at equilibrium.

\subsection{Finite-Market Design}
\label{subsec:finite-market}
Proposition~\ref{prop:local-capture} identifies full capture as the
zero-rent boundary at which every active actor is at its minimum
sustainable share. We now ask how protocol capture changes as a
designer moves toward that boundary while retaining an $m$-actor
market. 
For a feasible equal-value all-active $m$-actor PNE, two capture margins emerge. Along the competition margin,
holding $(\alpha,\kappa)$ fixed, a larger feasible population $m$ raises
$\chi_m$ while lowering
$\operatorname{HHI}=1/m$.
Along the extraction margin,
for fixed feasible $m$,
increasing either $\alpha$ or $\kappa$ raises $\chi_m$ and $q_*$, thereby reducing participation slack $\varepsilon_m:=1-mq_*$.
Consequently, for fixed $\alpha>1$ and $m$ admitting a Sybil-proof
all-active PNE, minimum Sybil-proof forfeiture
$\kappa=2^{1/\alpha}-1$ minimizes capture and maximizes participation
slack among the feasible Sybil-proof choices of $\kappa$.
Appendix~\ref{app:protocol-capture} gives the comparative-statics
calculations.

For three equal-value actors, the Sybil-proof design
$(\alpha,\kappa)=(2,1/2)$ admits both a full-support PNE
with $(\operatorname{HHI},\chi)=(1/3,1)$ and pair-support
PNEs with $(\operatorname{HHI},\chi)=(1/2,3/4)$.
Full capture is therefore attainable but not guaranteed,
even under equal values
(Appendix~\ref{app:Multiplicity-Equilibrium-Selection}).

\begin{figure}[tbp]
\centering
\includegraphics[width=\FIGWIDTH\textwidth]{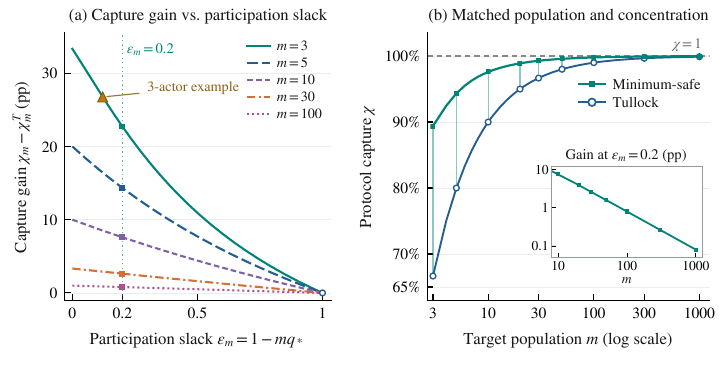}
\caption{Protocol capture at matched population and concentration.
All comparisons use equal-value symmetric PNEs with $m$ active actors ($\operatorname{HHI}=1/m$).
(a) Capture gain versus participation slack $\varepsilon_m$ along the minimum-safe frontier for fixed $m$. Squares mark
$\varepsilon=0.2$, the triangle marks $(m,\alpha,\kappa)=(3,2,\sqrt{2}-1)$,
and the open circle marks the Tullock endpoint $\varepsilon=1$.
(b) Minimum-safe designs at
$\varepsilon=1-mq_*=0.2$ versus standard
Tullock $(\alpha,\kappa)=(1,1)$.
The dashed line denotes full capture;
the inset shows capture gains in percentage points (pp).
}
\label{fig:capture-comparisons}
\end{figure}

Fig.~\ref{fig:capture-comparisons}(a) illustrates the
capture--slack trade-off along the minimum-safe frontier
for fixed target populations.
Panel~(b) examines how capture gains scale with market size.
For each target $m$, a minimum-safe design with
$\varepsilon_m=0.2$ is compared with standard Tullock
at the same active population and HHI.
Appendix~\ref{app:finite-market-figure} provides the calibration,
proves $0\le \chi_m-\chi_m^T\le 1/m$, and derives the
large-population asymptotics.
Sybil-proof non-Tullock designs can therefore deliver meaningful
capture gains for small active populations, while the available
gain necessarily vanishes as the target population grows.
Appendix~\ref{app:tullock-characterization} provides
the proof of Theorem~\ref{thm:tullock-characterization} and heterogeneous Tullock benchmark.

\begin{theorem}[Standard Tullock characterization]
\label{thm:tullock-characterization}
Within the partial-all-pay power family, standard Tullock
$(\alpha,\kappa)=(1,1)$ satisfies:
\textup{(i)} It is the unique Sybil-proof mechanism with
no finite uniform bound on equilibrium support size.
For every finite $m\ge2$, it admits full-support PNEs
on an open neighborhood of every positive equal-value
$m$-actor profile.
\textup{(ii)} For any positive finite value profile with
at least two actors, its unique actor-level PNE allocation
$\mathbf{x}^{T}$ satisfies
$\operatorname{HHI}(\mathbf{x}^{T})\leq
\operatorname{HHI}(\mathbf{x})$
for every PNE allocation $\mathbf{x}$ of any Sybil-proof
mechanism at the same value profile, with equality if
and only if $\mathbf{x}^{T}=\mathbf{x}$.
\end{theorem}
\section{Conclusion}
\label{sec:conclusion}
Within the two-parameter family of partial-all-pay power contests, Sybil-proof\-ness constrains the design space without collapsing it to a single benchmark: a continuum of intermediate mechanisms interpolating between standard proportional all-pay Tullock and the winner-take-all first-price limit remains Sybil-proof. 
In finite markets, this design freedom is economically meaningful, enabling a trade-off between participation slack and protocol capture. However, standard Tullock alone has unbounded participation
capacity and minimizes equilibrium allocation
concentration for a given value profile. 

These results show that participation, concentration, and protocol
capture cannot be evaluated in isolation. The active population is endogenous, and PNE multiplicity or nonexistence raises the question of which market structures emerge under repeated interaction.
Moreover, Sybil-proofness addresses splitting by a single
economic actor, but $\alpha>1$ also makes pooling positive bids increase
aggregate score. Whether mechanisms can simultaneously discourage
false-name manipulation and economically motivated
consolidation remains an open question, related to
collusion-resistant mechanism design~\cite{GafniYaish2024}.

Our MEV capture
measure ends with payment for the allocated right. Existing work
shows that the division of MEV depends on competition among searchers
\cite{MamageishviliEtAl2024}, while heterogeneity in block-production
rewards can feed into equilibrium and long-run stake concentration
\cite{BahraniEtAl2024}. This suggests a two-stage extension in
which the execution-right mechanism determines captured revenue, the
protocol decides whether to burn or redistribute revenue
\cite{Drake2023MEVBurn}, and validators respond through their staking
decisions. The key question is how protocol MEV capture shapes validator decentralization. Decentralization extends beyond stake and execution shares: geographic incentives can also generate concentration  \cite{YangEtAl2026Geo}. 

A further design tension concerns participation risk.
Within our family, Sybil-proofness requires positive
payments from losing bidders for every finite $\alpha$,
precluding ex-post individual rationality (nonnegative
realized utility in every allocation outcome) for positive
bids facing competition, despite nonnegative expected
utility at equilibrium.
Such participation risk makes
risk preferences relevant to equilibrium behavior,
raising the question of whether the minimum-share
requirement persists beyond risk neutrality~\cite{chen2019axiomatic}.
Motivated by a related open question in decentralized
procurement~\cite{GarimidiEtAl2026}, we ask whether
alternative allocation mechanisms can combine
Sybil-proofness, ex-post individual rationality,
broad participation, and low allocation concentration.

\ifnum\ANON=1
\else
    \subsubsection*{Acknowledgements}
    Funded by UKRI EPSRC (No. EP/Y028392/1): AI for Collective Intelligence (AI4CI). YL's PhD is funded by a China Scholarship Council/University of Bristol joint scholarship (No. 202506040173).
\fi

\bibliographystyle{splncs04}
\bibliography{references}

\appendix

\FloatBarrier
\section{Proofs for the Sybil-Proof Frontier}
\label{app:sybil-frontier}
\label{app:boundary-cases}

This appendix supplies the payment comparison and finite-portfolio argument
for Proposition~\ref{prop:same-score-frontier}, the global single-bid lemma
used below the frontier, and the strategic reduction in
Corollary~\ref{cor:single-bid-reduction}.
Unless stated otherwise, $\alpha\ge1$ and $\kappa\in[0,1]$.

\subsection{Score Normalization and Expected-Payment Comparison}

For clarity, the realized identity payment specified in the model is
\begin{equation}
  p_{ik}(\omega)
  =
  \begin{cases}
    y_{ik},&\text{if identity $(i,k)$ wins in outcome $\omega$},\\
    \kappa y_{ik},&\text{otherwise}.
  \end{cases}
  \label{eq:realized-payment}
\end{equation}

Fix an actor $i$ and its value $v_i\ge0$. In the payment calculations below,
suppress the actor index on its portfolio and score statistics: write
$Y=Y_i=(y_1,\ldots,y_s)$ and $Z=Z_i\ge0$. For $W>0$, put
\begin{equation}
  W=\sum_k y_k^\alpha,
  \quad B=\sum_k y_k,
  \quad H=\sum_k y_k^{\alpha+1},
  \quad c=c(Y_i)=W^{1/\alpha}.
  \label{eq:payment-comparison-quantities}
\end{equation}
The portfolio and $c$ both win with probability $W/(Z+W)$. Their expected
payments are
\begin{align}
  P_Y(Z)
  &=\kappa B+(1-\kappa)\frac{H}{Z+W},
  \label{eq:portfolio-expected-payment}\\
  P_c(Z)
  &=\kappa c+(1-\kappa)\frac{cW}{Z+W}.
  \label{eq:single-bid-expected-payment}
\end{align}
Allocation probabilities agree, so
$U_i(c,\mathbf Y_{-i};v_i)-U_i(Y_i,\mathbf Y_{-i};v_i)=P_Y(Z)-P_c(Z)$.
Consequently,
\begin{equation}
  P_Y(Z)-P_c(Z)
  =
  \kappa(B-c)
  -(1-\kappa)\frac{cW-H}{Z+W}.
\end{equation}
The two terms isolate the opposing effects of splitting. The norm inequality
gives $c\leq B$, so splitting weakly increases nominal exposure to loser
payments. Since every $y_k\leq c$, we have $H\leq cW$, so splitting weakly
reduces the winner-contingent payment.

Moreover,
\begin{equation}
  \frac{\mathrm d}{\mathrm dZ}
  [P_Y(Z)-P_c(Z)]
  =
  (1-\kappa)\frac{cW-H}{(Z+W)^2}\geq0.
  \label{eq:payment-difference-monotonicity}
\end{equation}
Thus $Z=0$ is the hardest environment for uniform score-preserving compression. For
a nontrivial portfolio, meaning at least two positive components,
$B-H/W>0$, and the condition at $Z=0$ is equivalent to
\begin{equation}
  \kappa
  \geq
  \frac{c-H/W}{B-H/W}.
  \label{eq:portfolio-specific-threshold}
\end{equation}
Zero-score portfolios and portfolios with one positive bid impose no
restriction. 

If $W=0$, every portfolio bid is zero and $c=0$. When $Z>0$, neither the
portfolio nor its score-equivalent single bid can win, and both pay zero. When
$Z=0$, the right is unallocated under the all-zero convention, so the same
conclusion holds. Zero-bid identities may therefore be removed without
changing allocation or payment.

A portfolio with only one positive bid is already a single-bid strategy
after zero bids are removed. Now suppose that a portfolio contains at least
two positive bids. Since
\begin{equation}
  \frac{H}{W}
  =
  \sum_k\frac{y_k^\alpha}{W}y_k
  \label{eq:threshold-weighted-average}
\end{equation}
is a weighted average of its positive bids,
\begin{equation}
  \frac{H}{W}
  \leq
  \max_k y_k
  <B.
  \label{eq:threshold-denominator-positive}
\end{equation}
Hence the denominator $B-H/W$ in
\eqref{eq:portfolio-specific-threshold} is strictly positive. Moreover,
$y_k\leq c$ for every $k$, so $H/W\leq c$ and the numerator is nonnegative.

Set $r=1/\alpha$ and normalize by score shares
$p_k=y_k^\alpha/W$. Then $\sum_kp_k=1$, $y_k=cp_k^r$, and the
portfolio-specific threshold becomes
\begin{equation}
  R_\alpha(\mathbf p)
  =
  \frac{1-\sum_kp_k^{1+r}}
       {\sum_kp_k^r-\sum_kp_k^{1+r}}.
\end{equation}
It depends only on the distribution of score across identities.

For $\alpha>1$, let $K=2^r-1$ and
$\phi_r(x)=Kx^r+(1-K)x^{1+r}$. The desired uniform bound
$R_\alpha(\mathbf p)\le K$ is equivalent to
$\sum_k\phi_r(p_k)\ge1$. The next binary inequality is the merging step
that proves this bound for arbitrary finite portfolios.

\subsection{Binary Subadditivity}
\label{app:binary-subadditivity}
\begin{lemma}
  \label{lem:binary-subadditivity}
  Fix $r\in(0,1)$, let $K=2^r-1$, and set
  $\phi_r(x)=Kx^r+(1-K)x^{1+r}$. For $x,y\geq0$ with $x+y\leq1$,
  \begin{equation}
    \phi_r(x)+\phi_r(y)\geq\phi_r(x+y).
    \label{eq:binary-subadditivity}
  \end{equation}
\end{lemma}
\begin{proof}
We prove
\eqref{eq:binary-subadditivity} for all $x,y\geq0$ with $x+y\leq1$.

If $x+y=0$, then $x=y=0$ and the claim is immediate. Otherwise, set
\begin{equation}
  s=x+y\in(0,1],
  \qquad
  a=\frac{x}{x+y}\in[0,1].
  \label{eq:binary-normalization}
\end{equation}
Thus $x=sa$ and $y=s(1-a)$. Define
\begin{align}
  D_r(a)
  &=a^r+(1-a)^r-1,
  \label{eq:binary-D}\\
  E_r(a)
  &=1-a^{1+r}-(1-a)^{1+r}.
  \label{eq:binary-E}
\end{align}
Both functions are nonnegative on $[0,1]$: the first assertion follows from
concavity of $t^r$, and the second from $t^{1+r}\leq t$ on this interval.
Direct substitution gives
\begin{equation}
  \phi_r(x)+\phi_r(y)-\phi_r(x+y)
  =
  s^r\bigl[KD_r(a)-(1-K)sE_r(a)\bigr].
  \label{eq:binary-gap}
\end{equation}
Because $s\leq1$, it is enough to prove
\begin{equation}
  KD_r(a)\geq(1-K)E_r(a).
  \label{eq:binary-gap-ratio-target}
\end{equation}

By symmetry, consider $a\in[0,1/2]$. The case $a=0$ is immediate. For
$a\in(0,1/2)$,
\begin{align}
  D_r'(a)
  &=r\bigl[a^{r-1}-(1-a)^{r-1}\bigr]>0,
  \label{eq:binary-D-derivative}\\
  E_r'(a)
  &=(1+r)\bigl[(1-a)^r-a^r\bigr]>0.
  \label{eq:binary-E-derivative}
\end{align}

We use the elementary monotone l'Hospital principle: if $F(0)=G(0)=0$,
$G'>0$ on $(0,b)$, and $F'/G'$ is nondecreasing, then $F/G$ is
nondecreasing. Indeed, for $a\in(0,b)$,
\begin{equation}
  \frac{F(a)}{G(a)}
  =
  \frac{
    \int_0^a \frac{F'(t)}{G'(t)}G'(t)\,\mathrm dt
  }{
    \int_0^a G'(t)\,\mathrm dt
  }
  \label{eq:monotone-lhospital-average}
\end{equation}
is a positive weighted average of $F'/G'$ over $[0,a]$. If a derivative is
singular at zero, the integrals are understood as improper integrals. The
identity follows by first integrating over $[\varepsilon,a]$ and then sending
$\varepsilon\downarrow0$.

It remains to show that $E_r'/D_r'$ is nondecreasing. Put
\begin{equation}
  z=\frac{a}{1-a}\in(0,1).
  \label{eq:binary-z-substitution}
\end{equation}
Direct simplification yields
\begin{equation}
  \frac{E_r'(a)}{D_r'(a)}
  =\frac{1+r}{r}H_r(z),
  \qquad
  H_r(z)
  =
  \frac{z^{1-r}(1-z^r)}{(1+z)(1-z^{1-r})}.
  \label{eq:binary-derivative-ratio}
\end{equation}
Set $\lambda=1-r\in(0,1)$. Then
\begin{equation}
  H_r(z)
  =
  \frac{z^\lambda-z}{(1+z)(1-z^\lambda)}.
  \label{eq:binary-H-lambda}
\end{equation}
Differentiation gives
\begin{equation}
  H_r'(z)
  =
  \frac{
    z^{\lambda-1}
    \bigl[\lambda(1-z^2)+z^{1+\lambda}-z^{1-\lambda}\bigr]
  }{
    (1+z)^2(1-z^\lambda)^2
  }.
  \label{eq:binary-H-derivative}
\end{equation}
All factors outside the square brackets are positive for $z\in(0,1)$. Write
$z=e^{-u}$, where $u=-\log z>0$. The bracket becomes
\begin{align}
  &\lambda(1-z^2)+z^{1+\lambda}-z^{1-\lambda}
  \notag\\
  &\quad=
  \lambda(1-e^{-2u})
  +e^{-(1+\lambda)u}
  -e^{-(1-\lambda)u}
  \notag\\
  &\quad=
  2e^{-u}\bigl[\lambda\sinh u-\sinh(\lambda u)\bigr].
  \label{eq:binary-hyperbolic-identity}
\end{align}
The function $\sinh$ is strictly convex on the positive half-line and
satisfies $\sinh 0=0$. Hence, for $u>0$ and $\lambda\in(0,1)$,
\begin{equation}
  \sinh(\lambda u)<\lambda\sinh u.
  \label{eq:binary-sinh-convexity}
\end{equation}
It follows that $H_r'(z)>0$. Thus $E_r'/D_r'$ is strictly increasing. The
strict form of the weighted-average argument shows that $E_r/D_r$ is strictly
increasing on $(0,1/2)$: the average in
\eqref{eq:monotone-lhospital-average} is strictly below its endpoint value,
and
\begin{equation}
  \left(\frac{E_r}{D_r}\right)'
  =
  \frac{D_r'}{D_r}
  \left(\frac{E_r'}{D_r'}-\frac{E_r}{D_r}\right)
  >0,\qquad 0<a<1/2.
  \label{eq:binary-strict-ratio-derivative}
\end{equation}

By continuity, the ratio extends strictly increasingly to $a=1/2$.
At the balanced split,
\begin{equation}
  D_r\left(\frac12\right)=2^{1-r}-1,
  \qquad
  E_r\left(\frac12\right)=1-2^{-r}.
  \label{eq:binary-balanced-values}
\end{equation}
Therefore, for $a\in(0,1/2]$,
\begin{equation}
  \frac{E_r(a)}{D_r(a)}
  \leq
  \frac{1-2^{-r}}{2^{1-r}-1}
  =
  \frac{2^r-1}{2-2^r}
  =
  \frac{K}{1-K}.
  \label{eq:binary-ratio-bound}
\end{equation}
This is equivalent to \eqref{eq:binary-gap-ratio-target}. Substitution into
\eqref{eq:binary-gap} proves \eqref{eq:binary-subadditivity}.

The strictness just established also identifies the binary equality cases.
If one input is zero, equality is immediate. If both inputs are positive,
equality in \eqref{eq:binary-gap-ratio-target} requires $a=1/2$, and then
equality in \eqref{eq:binary-gap} additionally requires $s=1$. Thus the only
nontrivial binary equality case is $x=y=1/2$.
\end{proof}

\subsection{Finite Portfolios and Equality Cases}

\paragraph{Finite portfolios.}
Assume first that $\alpha>1$.
The binary inequality applies whenever its two arguments are nonnegative and
their sum is at most one. Zero-score and one-positive-bid portfolios were
handled above. For a finite score-share vector $\mathbf p$ with $m\ge2$
positive entries, after discarding zeros, repeated merging gives
\begin{align}
  \sum_{k=1}^m\phi_r(p_k)
  &\geq
  \phi_r(p_1+p_2)+\sum_{k=3}^m\phi_r(p_k)
  \notag\\
  &\geq\cdots\geq
  \phi_r\left(\sum_{k=1}^m p_k\right)
  \notag\\
  &=\phi_r(1)=1.
  \label{eq:finite-merging-appendix}
\end{align}
This proves the required upper bound for every finite portfolio.

The equal-binary vector satisfies $R_\alpha(1/2,1/2)=K$, so this upper
bound is attained and compression fails at $Z=0$ when $\kappa<K$.
Since the payment gap is nondecreasing in $Z$, the
bound proves uniform compression for $\kappa\ge K$ against every
opponents' profile, independently of $v_i$.

\paragraph{The endpoint $\alpha=1$.}
When $\alpha=1$, $c=W=B$. For every nontrivial portfolio,
\begin{equation}
  \frac{c-H/W}{B-H/W}=1.
  \label{eq:alpha-one-threshold}
\end{equation}
Thus full forfeiture, $\kappa=1$, is necessary and sufficient for same-score
dominance. Equivalently, the payment difference is
\begin{equation}
  P_Y(Z)-P_c(Z)
  =
  -(1-\kappa)\frac{B^2-H}{Z+B}.
  \label{eq:alpha-one-payment-difference}
\end{equation}
For a portfolio with at least two positive bids,
\begin{equation}
  B^2-H
  =
  2\sum_{i<j}y_i y_j
  >0.
  \label{eq:alpha-one-strict-gap}
\end{equation}
Splitting therefore strictly lowers expected payment whenever $\kappa<1$,
while payments are equal at $\kappa=1$.

Together with the finite-portfolio argument above, this proves
Proposition~\ref{prop:same-score-frontier} on its full parameter domain.

\paragraph{Equality cases.}
Assume $\alpha>1$. Appendix~\ref{app:binary-subadditivity} shows that a
nontrivial binary merge is an equality only when its two arguments are both
$1/2$. If a score-share vector has at least three positive components, merging
any two positive components gives a positive sum strictly below one and hence
a strict first step. Therefore, ignoring zero entries and permutation,
\begin{equation}
  \mathbf p=\left(\frac12,\frac12\right)
  \label{eq:unique-threshold-equality}
\end{equation}
is the only nontrivial portfolio attaining the threshold
$2^{1/\alpha}-1$.

At the frontier $\kappa=2^{1/\alpha}-1$, this portfolio has the same expected
payment as its score-equivalent single bid at $Z=0$. For a nontrivial
portfolio, $H<cW$, so
\eqref{eq:payment-difference-monotonicity} is strict when $Z>0$. Payment
equality at the frontier therefore additionally requires $Z=0$. If
$\kappa$ is strictly above the frontier, every nontrivial portfolio has
strictly higher expected payment than its score-equivalent single bid.

Portfolios with one positive bid are identical to their score-equivalent
single bid for every parameter and external score. When $\alpha=1$, every
nontrivial portfolio attains the threshold $1$, and payments are equal at
$\kappa=1$ for every $Z$.

\subsection{Global Single-Bid Geometry Below the Frontier}
\label{app:single-bid-optimality}
\label{app:global-optimum-proof}

This subsection proves Lemma~\ref{lem:prescribed-single-bid-optimum},
which supplies the global, rather than merely stationary, optimum needed
by Proposition~\ref{prop:equal-binary-standard-attack}.
Throughout, fix $\alpha\ge1$, $\kappa\in[0,1]$, and $r=1/\alpha\in(0,1]$.
Recall
\[
  C(q)=\left(\frac{q}{1-q}\right)^r
       [\kappa+(1-\kappa)q],\qquad q\in[0,1),
\]
with $C(0)=0$. All derivative identities below are stated for $q\in(0,1)$.

Write $b(q)=(q/(1-q))^r$. Since
$b'(q)=rb(q)/[q(1-q)]$, direct differentiation gives
\begin{equation}
  C'(q)=b(q)\left[(1-\kappa)
  +\frac{r[\kappa+(1-\kappa)q]}{q(1-q)}\right],
  \label{eq:single-cost-first-derivative}
\end{equation}
\begin{equation}
  C''(q)=\frac{rb(q)}{q^2(1-q)^2}
  \left[q(1+r+\kappa(1-r))-\kappa(1-r)\right],
  \label{eq:single-cost-second-derivative}
\end{equation}
and
\begin{equation}
  qC'(q)-C(q)=\frac{b(q)}{1-q}
  \left[q(r+\kappa(1-r))-\kappa(1-r)\right].
  \label{eq:single-cost-tangent-surplus}
\end{equation}
Retain $q_*$ from \eqref{eq:global-share-threshold}, and define the
inflection threshold $q_{\mathrm I}$:
\begin{equation}
  q_{\mathrm I}
  =\frac{\kappa(1-r)}{1+r+\kappa(1-r)},
  \qquad
  q_*
  =\frac{\kappa(1-r)}{r+\kappa(1-r)}.
  \label{eq:single-cost-thresholds}
\end{equation}
If $\kappa>0$ and $r<1$, then $0<q_{\mathrm I}<q_*<1$:
$C''$ is negative on $(0,q_{\mathrm I})$ and positive on $(q_{\mathrm I},1)$.
If $\kappa=0$ or $r=1$, then $q_{\mathrm I}=q_*=0$ and
$C''(q)>0$ for every $q\in(0,1)$.
In all cases, for $q\in(0,1)$,
\eqref{eq:single-cost-tangent-surplus} is positive exactly when
$q>q_*$.

\begin{proof}[of Lemma~\ref{lem:prescribed-single-bid-optimum}]
Fix $q\in(q_*,1)$ and set $v=C'(q)$, which is finite and
positive by \eqref{eq:single-cost-first-derivative}.
For this proof only, write $h_q(t):=vt-C(t)=C'(q)t-C(t)$ for $t\in[0,1)$.
If $\kappa=0$ or $r=1$, \eqref{eq:single-cost-second-derivative} makes
$C$ strictly convex on $(0,1)$, so its strict tangent inequality makes
$q$ the unique maximizer of $h_q$ over $(0,1)$.
Moreover, \eqref{eq:single-cost-tangent-surplus} gives
$h_q(q)=qC'(q)-C(q)>0=h_q(0)$, so $q$ is uniquely optimal over $[0,1)$.

Now suppose $\kappa>0$ and $r<1$. This argument includes $\kappa=1$.
The derivative $C'$ strictly decreases on $(0,q_{\mathrm I})$, strictly
increases on $(q_{\mathrm I},1)$, and tends to $+\infty$ as $q\downarrow0$
and as $q\uparrow1$.
Since $q>q_*>q_{\mathrm I}$, exactly one
$a\in(0,q_{\mathrm I})$ also satisfies $C'(a)=C'(q)$.
The derivative of $h_q$ satisfies
\[
  h_q'(t)<0\ (0<t<a),\qquad
  h_q'(t)>0\ (a<t<q),\qquad
  h_q'(t)<0\ (q<t<1).
\]
Hence the only possible global maximizers are zero and $q$.
By \eqref{eq:single-cost-tangent-surplus},
$h_q(q)=qC'(q)-C(q)>0=h_q(0)$, while $h_q(t)\to-\infty$ as $t\uparrow1$.
Therefore $q$ is the unique global maximizer, proving the lemma.
\end{proof}

Thus the main-text equal-binary attack compares a portfolio with the
\emph{global} singleton supremum. The cost comparison in
Proposition~\ref{prop:equal-binary-standard-attack}, together with uniform
compression above the frontier, completes the proof chain for
Theorem~\ref{thm:standard-sybil-frontier}.

\subsection{Best-Response and PNE Compression}
\label{app:equilibrium-compression}

Assume $\kappa\geq2^{1/\alpha}-1$. For actor $i$ and finite portfolio
$Y_i$, define
\[
  W_i(Y_i)=\sum_k y_{ik}^\alpha,
  \qquad
  c(Y_i)=W_i(Y_i)^{1/\alpha}.
\]
Theorem~\ref{thm:standard-sybil-frontier} gives uniform score-preserving
compression: the same $c(Y_i)$ satisfies
\begin{equation}
  U_i(c(Y_i),\mathbf Y_{-i};v_i)\geq U_i(Y_i,\mathbf Y_{-i};v_i).
  \label{eq:compression-pointwise-dominance}
\end{equation}
for every value $v_i\ge0$ and every opponents' profile $\mathbf Y_{-i}$.

\paragraph{Best-response values.}

Every single bid is a one-component portfolio, so the false-name supremum is
at least the single-bid supremum. Conversely,
\eqref{eq:compression-pointwise-dominance} implies for every $Y_i$ that
\[
  U_i(Y_i,\mathbf Y_{-i};v_i)
  \leq
  \sup_{b_i\geq0}U_i(b_i,\mathbf Y_{-i};v_i).
\]
Taking the supremum over finite portfolios proves
the best-response identity in Corollary~\ref{cor:best-response-equivalence}.
This argument does not assume attainment of either supremum, including
when $Z_i=0$.

\paragraph{Single-identity equilibria remain equilibria.}

Let $\mathbf b^*$ be a PNE of $G^1$. For every actor $i$ and finite
false-name deviation $Y_i$,
\[
  U_i(Y_i,\mathbf b_{-i}^*;v_i)
  \leq U_i(c(Y_i),\mathbf b_{-i}^*;v_i)
  \leq U_i(b_i^*,\mathbf b_{-i}^*;v_i).
\]
The first inequality follows from uniform compression; the second is the original
single-bid best-response condition. Hence $\mathbf b^*$ is a PNE of $G^F$.

\paragraph{Compressing a false-name equilibrium.}

Let $\mathbf Y^*=(Y_1^*,\ldots,Y_n^*)$ be a PNE of $G^F$, and put
\[
  c_i^*=\left(\sum_k y_{ik}^{*\alpha}\right)^{1/\alpha}.
\]
Uniform compression and equilibrium optimality give opposite inequalities:
\begin{align}
  U_i(c_i^*,\mathbf Y_{-i}^*;v_i)&\geq U_i(Y_i^*,\mathbf Y_{-i}^*;v_i),
  \label{eq:compression-dominance-inequality}\\
  U_i(Y_i^*,\mathbf Y_{-i}^*;v_i)&\geq U_i(c_i^*,\mathbf Y_{-i}^*;v_i).
  \label{eq:compression-equilibrium-inequality}
\end{align}
Therefore actor $i$ is indifferent to its own compression.

For every opponent $j\ne i$,
$(c_j^*)^\alpha=\sum_k y_{jk}^{*\alpha}$. Compressing opponents therefore
preserves the aggregate external score faced by $i$. Since every payoff of
$i$ depends on opponents only through that score,
\begin{equation}
  U_i(\widehat Y_i,\mathbf c_{-i}^*;v_i)
  =U_i(\widehat Y_i,\mathbf Y_{-i}^*;v_i)
  \label{eq:external-score-invariance}
\end{equation}
for every own finite strategy $\widehat Y_i$.

Fix any single bid $b_i\geq0$. Combining equilibrium indifference,
external-score invariance, and the false-name best-response condition yields
\[
\begin{aligned}
  U_i(c_i^*,\mathbf c_{-i}^*;v_i)
  &=U_i(c_i^*,\mathbf Y_{-i}^*;v_i)\\
  &=U_i(Y_i^*,\mathbf Y_{-i}^*;v_i)\\
  &\geq U_i(b_i,\mathbf Y_{-i}^*;v_i)\\
  &=U_i(b_i,\mathbf c_{-i}^*;v_i).
\end{aligned}
\]
Thus $\mathbf c^*=(c_1^*,\ldots,c_n^*)$ is a PNE of $G^1$.

Compression preserves every actor's score and hence the actor-level
allocation vector. Own-compression indifference, together with unchanged
allocation and value, implies unchanged expected payment. Utilities and total
protocol revenue are consequently unchanged as well. 

\paragraph{Positive identities in equilibrium.}
No PNE of $G^F$ has exactly one active actor: scaling all of that actor's
positive bids by a common factor in $(0,1)$ preserves its sure allocation
and strictly lowers its positive expected payment. Hence, in any nonzero
PNE, every active actor faces $Z_i>0$. For $\alpha>1$ in the safe region,
the strictness analysis above shows that a portfolio with two or more
positive bids is strictly improved by compression at such an external
score. Every PNE portfolio therefore has at most one positive bid per
actor. At $(\alpha,\kappa)=(1,1)$, instead, $W_i=B_i$ and $P_i=B_i$,
so only each actor's total bid matters, as stated after
Corollary~\ref{cor:single-bid-reduction}.

\FloatBarrier
\section{Proofs for Best Responses and Equilibria}
\label{app:best-response}
\label{app:participation}

Throughout this appendix, assume $\alpha>1$ and $\kappa\in(0,1]$, and
write $r=1/\alpha$. Individual best-response analysis allows any finite
$v_i\ge0$ and requires \mbox{$Z_i>0$}. The support analysis assumes positive
finite values, as in Theorem~\ref{thm:fixed-support}. All equilibrium
claims here concern $G^1$; Corollary~\ref{cor:single-bid-reduction}
transfers the resulting PNE outcomes to $G^F$ in the Sybil-proof region.

\subsection{Exact Single-Bid Best Response: Share Parametrization}
\label{app:br-scaling-proof}

Recall $b(q)$ and $C(q)$ from \eqref{eq:single-bid-share} and
\eqref{eq:single-bid-cost}. For actor $i$ facing $Z_i>0$, implementing
share $q\in[0,1)$ requires bid $Z_i^{1/\alpha}b(q)$ and has expected
payment $Z_i^{1/\alpha}C(q)$. Thus the reduced utility is
\begin{align}
 u_i\!\left(Z_i^{1/\alpha}b(q);v_i,Z_i\right)
 &=v_iq-Z_i^{1/\alpha}C(q)\notag\\
 &=Z_i^{1/\alpha}\left[\theta_iq-C(q)\right],
 \qquad \theta_i=\frac{v_i}{Z_i^{1/\alpha}}.
\end{align}
The map $q\mapsto Z_i^{1/\alpha}b(q)$ is a bijection from $[0,1)$ onto
$[0,\infty)$, and the multiplicative factor $Z_i^{1/\alpha}$ is positive.
Consequently the global best-response shares maximize
$\theta_iq-C(q)$, with a unique implementing bid for each share.
The first-order condition $C'(q)=\theta_i$ is necessary for a positive
optimum; the following endpoint and global comparison determine which
stationary shares actually are best responses.

\subsection{Endpoint, Average Cost, and Complete Correspondence}
\label{app:entry-threshold-proof}

We identify the boundary share at which positive bidding ties with the
zero-bid option.
Recall the equivalent forms of the sustainable threshold:
\begin{equation}
  q_*=\frac{\kappa(1-r)}{r+\kappa(1-r)}
  =\frac{\kappa(\alpha-1)}{1+\kappa(\alpha-1)}.
  \label{eq:qg-equals-qstar}
\end{equation}
Moreover $q_{\mathrm I}<q_*$, so $C''>0$ on $[q_*,1)$.

For $q\in(0,1)$, define average cost $AC(q)=C(q)/q$. Then
\[
  AC'(q)=\frac{qC'(q)-C(q)}{q^2}.
\]
By~\eqref{eq:single-cost-tangent-surplus}, this derivative is negative below
$q_*$, zero at $q_*$, and positive above it. Thus $q_*$ is the unique
minimum-average-cost share. Since
\[
  \frac{q_*}{1-q_*}=\kappa(\alpha-1),
\]
direct substitution yields
\begin{equation}
  \Theta
  :=\frac{C(q_*)}{q_*}
  =C'(q_*)
  =\frac{\alpha}{\alpha-1}
   [\kappa(\alpha-1)]^{1/\alpha}.
  \label{eq:theta-average-cost}
\end{equation}
Consequently $C(q)\geq\Theta q$ for every $q\in(0,1)$, with equality only at
$q_*$. At normalized value $\Theta$, exit and $q_*$ therefore tie at zero
utility and every other positive share is strictly worse.

Because $C''>0$ on $[q_*,1)$, $C'$ is strictly increasing there. Equations
~\eqref{eq:single-cost-first-derivative} and
~\eqref{eq:theta-average-cost} give
\[
  C'(q_*)=\Theta,
  \qquad
  \lim_{q\uparrow1}C'(q)=+\infty.
\]
Hence
\begin{equation}
  C'\big|_{[q_*,1)}:[q_*,1)\longrightarrow[\Theta,\infty)
  \label{eq:cp-bijection}
\end{equation}
is a continuous bijection. Thus each normalized value $\theta\ge\Theta$
determines a unique stationary share on $[q_*,1)$.

\begin{proof}[of Theorem~\ref{thm:exact-best-response}]
For the normalized scalar problem, let $\theta\ge0$.
If $\theta<\Theta$, the average-cost inequality gives
$\theta q-C(q)<0$ for every $q\in(0,1)$, so zero is uniquely optimal.
At $\theta=\Theta$, the best-response set is exactly $\{0,q_*\}$.
If $\theta>\Theta$, the bijection \eqref{eq:cp-bijection} supplies a unique
$q_+\in(q_*,1)$ with $C'(q_+)=\theta$.
Since $q_+>q_*$,
Lemma~\ref{lem:prescribed-single-bid-optimum} makes $q_+$ the unique global
maximizer of $\theta t-C(t)$ over $t\in[0,1)$.
Taking $\theta=\theta_i$ and applying the scaling in
Appendix~\ref{app:br-scaling-proof} proves
Theorem~\ref{thm:exact-best-response}, including the case $v_i=0$.

\end{proof}

At break-even entry, the positive best-response bid is
\[
  b_*(Z_i)=Z_i^{1/\alpha}b(q_*)
          =Z_i^{1/\alpha}[\kappa(\alpha-1)]^{1/\alpha}.
\]
Above entry, the bid is
$Z_i^{1/\alpha}b\bigl(q_+(v_i,Z_i)\bigr)$.
These bids are finite because the relevant shares are strictly below one.

\subsection{Monotonicity of $\Phi$ on the Sustainable Branch}
\label{app:phi-monotonicity}

For the next calculation suppress the actor index on $v_i$, $b_i$,
$x_i$, and $Z_i$.
At a profile with total score $T>0$, let $\tau=T^{1/\alpha}$ and let an
active actor have share $x=b^\alpha/T<1$, so $b=\tau x^r$. Its external score
is $Z=T(1-x)>0$ and hence $Z^r=\tau(1-x)^r$. The stationary condition
$v/Z^r=C'(x)$ becomes
\begin{equation}
  \frac v\tau=(1-x)^rC'(x)=\Phi(x),
  \label{eq:phi-cost-identity}
\end{equation}
where direct substitution gives exactly~\eqref{eq:phi-definition}.
At a global best response one must additionally have $x\ge q_*$.
At the endpoint,
\begin{equation}
  \Phi_*:=\Phi(q_*)=(1-q_*)^r\Theta,
  \qquad
  \frac{\Theta}{\Phi_*}
  =[1+\kappa(\alpha-1)]^{1/\alpha}>1.
  \label{eq:entry-incumbency-wedge}
\end{equation}

To establish monotonicity, write $\alpha=1/r$.
Differentiation and collection of terms gives
\begin{equation}
  \Phi'(x)
  =r(1-\kappa)x^{r-1}
   +\frac{rx^{r-2}}{(1-x)^2}J(x),
  \label{eq:phi-derivative}
\end{equation}
where
\begin{equation}
  J(x)
  =\kappa[(r-1)+(2-r)x]
   +(1-\kappa)x[r+(1-r)x].
  \label{eq:phi-J}
\end{equation}
Furthermore,
\[
  J'(x)=\kappa(2-r)+(1-\kappa)[r+2(1-r)x]>0
\]
and direct substitution gives $J(q_*)=q_*^2>0$. Therefore
$\Phi'(x)>0$ for every $x\in[q_*,1)$. Since
$\Phi(x)\to\infty$ as $x\uparrow1$, the inverse
$\Psi=\Phi^{-1}:[\Phi_*,\infty)\to[q_*,1)$ is well defined.

\subsection{Fixed-Support PNE Characterization}
\label{app:fixed-support}

If exactly one actor bids $b_i>0$, it wins surely and pays $b_i$, but every
$b_i'\in(0,b_i)$ preserves allocation and strictly lowers payment. Hence no
PNE has exactly one active actor. At the all-zero profile, any actor with
$v_i>0$ can bid some $b_i\in(0,v_i)$, win surely, and earn positive utility.
Thus with positive values every PNE has at least two active actors.

Fix $S\subseteq N$ with $|S|\geq2$. As in the main text, put
\[
 \bar\tau_S=\frac{\min_{i\in S}v_i}{\Phi_*},\qquad
 F_S(\tau)=\sum_{i\in S}\Psi(v_i/\tau),\qquad
 0<\tau\le\bar\tau_S.
\]
Each term $\Psi(v_i/\tau)$ is continuous and
strictly decreasing in $\tau$, so $F_S$ is continuous and strictly decreasing.
As $\tau\downarrow0$, every term approaches one and hence
$F_S(\tau)\to|S|>1$. At $\bar\tau_S$, at least one weakest actor is exactly
at $q_*$. It follows that
\begin{equation}
  F_S(\tau)=1
  \quad\text{has a unique solution in }(0,\bar\tau_S]
  \quad\Longleftrightarrow\quad
  F_S(\bar\tau_S)\leq1.
  \label{eq:support-candidate-existence}
\end{equation}
Equality in the last condition places at least one active actor at $q_*$;
strict inequality places every active actor strictly above $q_*$.
The root supplies a candidate satisfying all active actors' global
best-response conditions. It is a PNE only if every outsider also finds
zero optimal.

\begin{proof}[of Theorem~\ref{thm:fixed-support}]
Suppose first that a PNE with support $S$ exists. Every active share lies in
$[q_*,1)$ by Theorem~\ref{thm:exact-best-response}, and
\eqref{eq:phi-cost-identity} gives
$x_i=\Psi(v_i/\tau)$. The shares sum to one, so $F_S(\tau)=1$. Their inverse
domains imply $\tau\leq\bar\tau_S$, and monotonicity yields
$F_S(\bar\tau_S)\leq1$. An outsider $j$ faces external score
$T=\tau^\alpha$. 
By Theorem~\ref{thm:exact-best-response}, zero is a best
response exactly when $v_j\leq\tau\Theta$.

Conversely, assume the two stated conditions and take the unique root
$\tau_S$. For $i\in S$, define $x_i=\Psi(v_i/\tau_S)$ and
$b_i=\tau_Sx_i^r$. The root makes the shares sum to one. Combining
$v_i/\tau_S=\Phi(x_i)$ with~\eqref{eq:phi-cost-identity} gives
$v_i/Z_i^r=C'(x_i)$. If $x_i>q_*$, Theorem~\ref{thm:exact-best-response} makes $b_i$ the
unique global best response; if $x_i=q_*$, it is a global best response tied
with exit. Every outsider's inequality makes zero a best response. Hence the
profile is a PNE. The unique scalar root and injective $\Phi$ give uniqueness
within $S$. All best responses are unique exactly under the two strictness
conditions stated in the theorem.
\end{proof}

\subsection{Equal-Value Participation Capacity}

\begin{proof}[of Corollary~\ref{cor:active-support-ceiling}]
Consider any profile with $m\ge2$ active actors whose positive bids are
global best responses, and let $S$ denote its active support.
Each active actor faces positive external score,
so Theorem~\ref{thm:exact-best-response} gives $x_i\ge q_*$.
Summing yields $mq_*\le1$ and therefore
$m\le\lfloor1/q_*\rfloor=M(\alpha,\kappa)$.
Cauchy--Schwarz gives
\[
 \operatorname{HHI}(\mathbf x)=\sum_{i\in S}x_i^2
 \ge\frac{(\sum_{i\in S}x_i)^2}{m}
 =\frac1m\ge\frac1{M(\alpha,\kappa)}.
\]

Consider exactly $m$ actors with common value $v>0$ and full support. By
injectivity of $\Phi$, any PNE gives equal values equal shares, so
$x_i=1/m$. Necessity is therefore $1/m\geq q_*$. Conversely, if this
inequality holds, set
\[
  \tau_m=\frac{v}{\Phi(1/m)},
  \qquad b_m=\tau_m m^{-r}.
\]
The bids generate total score $\tau_m^\alpha$ and share $1/m$ for every
actor. Equation~\eqref{eq:phi-cost-identity} and the Theorem~\ref{thm:exact-best-response} make
each bid a global best response. There are no outsiders. The profile is
strict exactly when $1/m>q_*$, and uniqueness within full support follows
from Theorem~\ref{thm:fixed-support}.
\end{proof}

Since $1/q_*=1+1/[\kappa(\alpha-1)]$, this iff condition gives a maximum of
$M(\alpha,\kappa)$ equal-value active actors when $M\geq2$. If $M=1$,
no PNE exists for positive values, since zero- and one-active PNEs are impossible. Combining that necessary count restriction with the exact
Sybil-proof lower bound gives the necessary parameter interval
\[
 \kappa_S(\alpha)\le\kappa\le\frac{1}{(m-1)(\alpha-1)}.
\]

Within the parameter domain, this interval also suffices for an all-active
PNE in an instance of exactly $m$ equal-value actors. For heterogeneous
values or a support with outsiders it remains only a necessary parameter
restriction; the full test is Theorem~\ref{thm:fixed-support}.

\subsection{Minimum-Safe Frontier and Large-Population Scaling}

On the minimum-safe frontier $\kappa_S(\alpha)=2^{1/\alpha}-1$, the exact
maximum equal-value all-active population is
\begin{equation}
  M_S(\alpha)
  =\left\lfloor
    1+\frac{1}{(\alpha-1)(2^{1/\alpha}-1)}
   \right\rfloor.
  \label{eq:safe-support-ceiling}
\end{equation}
Table~\ref{tab:safe-frontier-endpoints} also records the separately proved
standard-Tullock endpoint $\alpha=1$.

\begin{table}[t]
  \centering
  \caption{Exact equal-value all-active capacity on the minimum-safe
  frontier. The same entries remain upper bounds for arbitrary PNE support.}
  \label{tab:safe-frontier-endpoints}
  \small
  \begin{tabular}{@{}llll@{}}
    \toprule
    Regime & $\kappa_S$ & $q_*$ & exact capacity \\
    \midrule
    $\alpha=1$ & $1$ & $0$ & unbounded \\
    $\alpha=2$ & $\sqrt2-1$ & $1-1/\sqrt2$ & $3$ \\
    $\alpha\to\infty$ & $\sim\ln2/\alpha$
      & $\to\ln2/(1+\ln2)$ & $\to2$ \\
    \bottomrule
  \end{tabular}
\end{table}

Along $\kappa_S(\alpha)=2^{1/\alpha}-1$,
$(\alpha-1)\kappa_S(\alpha)\to\ln2$, which proves the final row of
Table~\ref{tab:safe-frontier-endpoints}. At $\alpha=2$, the exact capacity
is three. The unique crossing at which the general safe support ceiling falls
from three to two solves
$(\alpha-1)(2^{1/\alpha}-1)=1/2$ and is approximately
$2.72945684897$.

\paragraph{Large-population scaling.}

The continuous safe capacity
\[
 \overline M_S(\alpha)
 =1+\frac{1}{(\alpha-1)(2^{1/\alpha}-1)}
\]
is a convenient way to locate integer capacity boundaries; its floor is
$M_S$. To check monotonicity, put $r=1/\alpha$ and $L=\log2<1$.
Then
\[
 (\alpha-1)(2^{1/\alpha}-1)=(1-r)\int_0^L e^{ru}\,du,
\]
whose derivative in $r$ is
$\int_0^L e^{ru}[(1-r)u-1]\,du<0$.
The product therefore increases strictly with $\alpha$, from zero to
$\log2$. For any integer $m\geq3$, the equation
\[
 (\alpha_m^*-1)(2^{1/\alpha_m^*}-1)=\frac1{m-1}
\]
has a unique solution. Sybil-proofness and an $m$-actor PNE require
$\alpha\leq\alpha_m^*$. On this boundary equal-value instances attain
capacity $m$ with weak exit ties. The resulting crossings are:
\begin{center}
\begin{tabular}{@{}rrr@{}}
\toprule
$m$ & $\alpha_m^*$ & $\kappa_S(\alpha_m^*)$\\
\midrule
10 & 1.13145294 & 0.84525391\\
20 & 1.05678352 & 0.92688115\\
50 & 1.02100286 & 0.97168515\\
100 & 1.01024452 & 0.98599138\\
1000 & 1.00100239 & 0.99861226\\
\bottomrule
\end{tabular}
\end{center}
Equal-value instances attain these crossings, while for heterogeneous values
they remain necessary support ceilings. As $\alpha\downarrow1$,
$\overline M_S(\alpha)\sim1/(\alpha-1)$, whereas at the Tullock
endpoint every finite equal-value population is feasible, as proved in
Appendix~\ref{app:tullock-endpoint}.

\FloatBarrier

\FloatBarrier
\section{Three-Actor Equilibrium Details}
\label{app:three-actor}

Assume $\alpha>1$, $\kappa\in(0,1]$, and positive finite values
$v_1,v_2,v_3$. Appendix~\ref{app:participation} excludes zero- and
one-active PNEs, leaving supports $123$, $12$, $13$, and $23$.
Theorem~\ref{thm:fixed-support} gives at most one PNE on each support.
Throughout, a support candidate satisfies the active actors' global
best-response conditions; it is a PNE only after every outsider's entry
condition is checked.

\subsection{Full-Support and Pair-Support Predicates}

Order the values as $v_1\geq v_2\geq v_3$ and normalize $v_3=1$.
Write $\rho_1=v_1/v_3$ and $\rho_2=v_2/v_3$. Full support is impossible
if $3q_*>1$. Otherwise, $\bar\tau_{123}=1/\Phi_*$, so its candidate
exists exactly when
\begin{equation}
  \Psi(\rho_1\Phi_*)+\Psi(\rho_2\Phi_*)+q_*\leq1.
  \label{eq:full-support-test}
\end{equation}
There are no outsiders, so this is also the full-support PNE test.
Strict inequality gives a strict PNE; equality puts a weakest actor at
$q_*$, tied with exit. On the boundary, write $x_3=q_*$, $x_2=s$,
and $x_1=1-q_*-s$. The nonempty interval
$q_*\leq s\leq(1-q_*)/2$ parameterizes that boundary by
\begin{equation}
  \rho_1(s)=\frac{\Phi(1-q_*-s)}{\Phi_*},
  \qquad
  \rho_2(s)=\frac{\Phi(s)}{\Phi_*}.
  \label{eq:full-support-boundary}
\end{equation}
If $3q_*=1$, this reduces to the single equal-value point.

\begin{figure}[tbp]
  \centering
  \includegraphics[width=\textwidth,
    trim=0bp 100bp 0bp 12.8bp,clip]
    {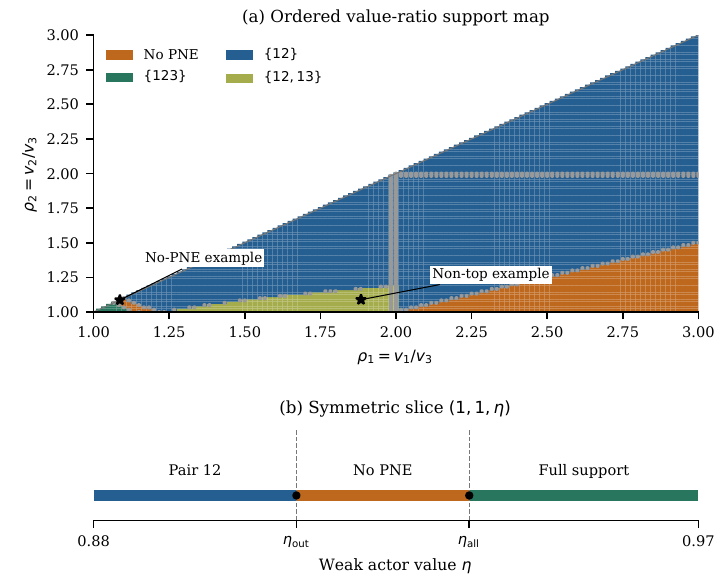}
  \caption{Three-actor PNE support structure at $\alpha=2$ and
  $\kappa=\sqrt2-1$. Each cell in the displayed $121$-by-$121$
  ordered value-ratio grid is classified by the full active-support
  and outsider-entry predicates. Colors give the complete PNE support
  set, gray points flag near ties, and the two stars mark the no-PNE
  and non-top-support examples.}
  \label{fig:three-actor-support-illustrations}
\end{figure}

Pair supports are impossible if $2q_*>1$. Suppose $2q_*\leq1$, and
consider a pair with values $v_H\geq v_L$. If the lower-value actor has
share $y\in[q_*,1/2]$, the other has share $1-y$, and the candidate
satisfies
\begin{equation}
  \frac{v_H}{v_L}
  =\mathcal R_{\rm pair}(y):=\frac{\Phi(1-y)}{\Phi(y)},
  \qquad
  \tau=\frac{v_L}{\Phi(y)}.
  \label{eq:pair-support-map}
\end{equation}
For $q_*<1/2$, strict monotonicity of $\Phi$ on its sustainable branch
makes $\mathcal R_{\rm pair}$ strictly decreasing. Thus a unique pair
candidate exists exactly when
\[
  1\leq\frac{v_H}{v_L}
  \leq\frac{\Phi(1-q_*)}{\Phi_*}.
\]
The same condition covers $q_*=1/2$, when only equal values and
$y=1/2$ are possible. The outsider of value $v_O$ stays out exactly when
\begin{equation}
  v_O\leq v_L\frac{\Theta}{\Phi(y)}.
  \label{eq:pair-outsider-test}
\end{equation}
A pair candidate is therefore a PNE exactly when
\eqref{eq:pair-outsider-test} also holds. It is strict exactly when
$y>q_*$ and the outsider inequality is strict. At equality in the
outsider test, zero and a positive entry bid are both best responses.
Figure~\ref{fig:three-actor-support-illustrations} applies these complete
support tests to the ordered value-ratio window.

\subsection{A Sybil-Proof No-PNE Interval}

Take $\alpha=2$, $\kappa=\sqrt2-1$, and values $(1,1,\eta)$ with
$0<\eta\leq1$. Define
\begin{equation}
  \eta_{\mathrm{out}}
  :=\frac{\Theta}{\Phi(1/2)},
  \qquad
  \eta_{\mathrm{all}}
  :=\frac{\Phi_*}{\Phi((1-q_*)/2)}.
  \label{eq:three-actor-thresholds}
\end{equation}
For full support, the scalar endpoint test is
\[
  F_{123}(\bar\tau_{123})
  =2\Psi(\Phi_*/\eta)+q_*\leq1.
\]
Its left-hand side strictly decreases with $\eta$ and equals one at
$\eta=\eta_{\rm all}$. At that endpoint the shares are
$((1-q_*)/2,(1-q_*)/2,q_*)$. Consequently full support is a PNE
exactly when $\eta\geq\eta_{\rm all}$, and is strict exactly when
$\eta>\eta_{\rm all}$.

On support $12$, symmetry gives shares $1/2$ and scale
$\tau_{12}=1/\Phi(1/2)$. Since $1/2>q_*$, both active bids are
unique global best responses. Actor 3 stays out exactly when
$\eta\leq\tau_{12}\Theta=\eta_{\rm out}$; this PNE is strict below
that threshold and non-strict at equality.

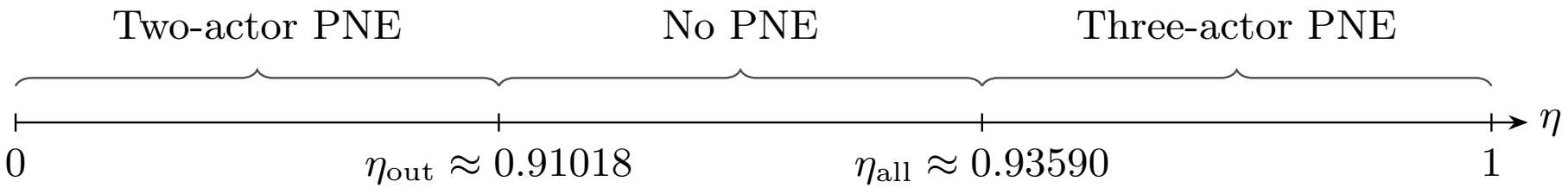
\begin{figure}[tbp]
  \centering
\begin{tikzpicture}[x=1cm,y=1cm,font=\small]
  \foreach \xa/\xb in {0.10/3.80,3.80/7.50,7.50/11.40}
    \draw[decorate,decoration={brace,amplitude=3.5pt},
          draw=black!70,line width=0.45pt]
      (\xa,0.28)--(\xb,0.28);
  \node at (1.95,0.75) {Two-actor PNE};
  \node at (5.65,0.75) {No PNE};
  \node at (9.45,0.75) {Three-actor PNE};
  \draw[-{Stealth[length=1.5mm]},line width=0.45pt]
    (0.10,0)--(11.68,0);
  \foreach \xx in {0.10,3.80,7.50,11.40}
    \draw[line width=0.45pt] (\xx,-0.07)--(\xx,0.07);
  \node[anchor=north] at (0.10,-0.09) {$0$};
  \node[anchor=north] at (3.80,-0.09)
    {$\eta_{\mathrm{out}}\approx0.91018$};
  \node[anchor=north] at (7.50,-0.09)
    {$\eta_{\mathrm{all}}\approx0.93590$};
  \node[anchor=north] at (11.40,-0.09) {$1$};
  \node[anchor=west,inner sep=0pt] at (11.76,0) {$\eta$};
\end{tikzpicture}
  \caption{PNE regimes for $(\alpha,\kappa)=(2,\sqrt{2}-1)$ and
  $(v_1,v_2,v_3)=(1,1,\eta)$. Horizontal spacing is schematic.
  Both boundary points belong to the adjacent PNE regimes.}
  \label{fig:pne-regimes}
\end{figure}

If support $13$ has a sustainable candidate, value ordering gives
$x_1\geq1/2$, including equality when $\eta=1$. Hence
\[
  \tau_{13}\leq\frac1{\Phi(1/2)},
  \qquad
  \tau_{13}\Theta\leq\eta_{\rm out}<1.
\]
The inactive actor 2 has value one and therefore enters. If the
candidate does not exist, that support already fails. Support $23$
fails symmetrically. These four tests show that no PNE exists exactly
on the interval
\[
  0.9101797211\ldots
  =\eta_{\rm out}
  <\eta<
  \eta_{\rm all}
  =0.9359020745\ldots.
\]
Each endpoint belongs to the adjacent non-strict PNE regime. By
Corollary~\ref{cor:pure-equilibrium-compression}, nonexistence on the
open interval also holds in the false-name game.
Figure~\ref{fig:pne-regimes} summarizes the three
equilibrium regimes along this value slice.

\subsection{Equal-Value Multiplicity and Equilibrium Selection}
\label{app:Multiplicity-Equilibrium-Selection}

Let all three values equal $v>0$ and put
$\lambda=\kappa(\alpha-1)$. A full-support candidate is symmetric
and is a PNE exactly when
\begin{equation}
  \lambda\leq\frac12.
  \label{eq:equal-full-condition}
\end{equation}
Each symmetric pair support is a PNE exactly when
\begin{equation}
  \lambda\leq1
  \qquad\text{and}\qquad
  \frac{\Theta}{\Phi(1/2)}\geq1.
  \label{eq:equal-pair-condition}
\end{equation}
The first pair condition sustains the active shares $1/2$; the second
deters the equal-value outsider. Full support is strict exactly when
\eqref{eq:equal-full-condition} is strict, and a pair PNE is strict
exactly when both inequalities in \eqref{eq:equal-pair-condition}
are strict.

For $(\alpha,\kappa)=(1.4,1)$, $\lambda=0.4<1/2$ and
$\Theta/\Phi(1/2)\approx1.0445>1$, giving four strict PNEs: full
support and all three pairs. At $\alpha=3$ and
$\kappa=2^{1/3}-1$, instead, $\lambda\approx0.51984>1/2$ and
$\Theta/\Phi(1/2)\approx0.96175<1$. Every support fails, so this
equal-value game has no PNE despite lying on the Sybil-proof frontier.

For the capture-selection example in Section~\ref{subsec:finite-market},
take $(\alpha,\kappa)=(2,1/2)$. Here $q_*=1/3$ and
$\Theta=\sqrt2$. The full-support bids $(v/2,v/2,v/2)$ generate
$\tau=\sqrt3v/2$ and shares $x_i=1/3$. Direct substitution gives
$\Phi(1/3)=2/\sqrt3$, so $v/\tau=\Phi(1/3)$ and every active
bid is a global best response tied with exit. Expected payments are
\[
  P_i=\left(\frac12+\frac12\cdot\frac13\right)\frac v2
  =\frac v3.
\]
Thus every actor earns zero utility, $V=v$, $R=v$,
$\chi=1$, and $\operatorname{HHI}=1/3$.

The pair bids $(v/2,v/2,0)$ generate $\tau=v/\sqrt2$ and active
shares $1/2$. Since $\Phi(1/2)=\sqrt2$ and $1/2>q_*$, both
active bids are unique positive global best responses. The outsider
test binds at $v=\tau\Theta$, so zero is a best response tied with
positive entry. Each active actor pays
\[
  P_i=\left(\frac12+\frac12\cdot\frac12\right)\frac v2
  =\frac{3v}{8}
\]
and earns $v/8>0$. Hence this profile, and each of its permutations,
is a PNE with $V=v$, $R=3v/4$, $\chi=3/4$, and
$\operatorname{HHI}=1/2$. This verifies the main-text distinction
between attainable full capture and capture across all PNEs.

\subsection*{Additional example}

The second star in Figure~\ref{fig:three-actor-support-illustrations}
illustrates a non-top support. Take $\alpha=2$,
$\kappa=\sqrt2-1$, $\tau=1$, $x_1=0.69$, and $x_3=0.31$.
Set $v_1=\Phi(0.69)\approx2.0757$,
$v_3=\Phi(0.31)\approx1.1016$, and $v_2=1.2$.
Then $v_1>v_2>v_3$, both active shares exceed $q_*$, and
$v_2<\Theta=2\sqrt{\sqrt2-1}\approx1.2872$.
The exact best-response and outsider tests therefore give a strict PNE
on support $\{1,3\}$, although actor 2 has the intermediate value.

\FloatBarrier
\section{Concentration and Heterogeneity}
\label{app:heterogeneous-concentration}
\label{app:concentration}

Throughout this appendix, fix $\alpha>1$, $\kappa\in(0,1]$, and
positive finite values. The equilibrium statements concern $G^1$;
in the Sybil-proof region they also describe actor-level false-name
PNE outcomes by Corollary~\ref{cor:pure-equilibrium-compression}.

\subsection{Static Bounds and Attainment}
\label{app:concentration-bounds}

\begin{proof}[of Proposition~\ref{prop:heterogeneous-concentration}]
Let $S$ be the active support and $m=|S|\ge2$.
Every active actor satisfies $x_i\ge q_*$, and
$\sum_{i\in S}x_i=1$, hence $mq_*\le1$.
Cauchy--Schwarz gives
$\operatorname{HHI}(\mathbf x)=\sum_{i\in S}x_i^2\ge1/m$,
with equality precisely when $x_i=1/m$ for every $i\in S$.
Since $v_i=\tau\Phi(x_i)$ with a common $\tau>0$ and
$\Phi$ strictly increasing on $[q_*,1)$, equal active shares are
equivalent to equal active values.

For the upper bound, write
\[
 s_i:=x_i-q_*\ge0,\qquad
 \sum_{i\in S}s_i=\varepsilon_m:=1-mq_*.
\]
Then
\begin{align*}
 \operatorname{HHI}(\mathbf x)
 &=mq_*^2+2q_*\varepsilon_m+\sum_{i\in S}s_i^2\\
 &\le mq_*^2+2q_*\varepsilon_m+\varepsilon_m^2
 =\frac1m+\frac{m-1}{m}(1-mq_*)^2.
\end{align*}
Here $\sum_i s_i^2\le(\sum_i s_i)^2$ because $s_i\ge0$.
For $\varepsilon_m>0$, equality holds exactly when one actor receives
all residual share; for $\varepsilon_m=0$, every share equals
$q_*=1/m$. Thus, up to permutation, the maximizing share vector is
\begin{equation}
 \mathbf x^{\max}
 =\bigl(1-(m-1)q_*,q_*,\ldots,q_*\bigr).
 \label{eq:concentration-extremal-shares}
\end{equation}
Since $x_{\min}\ge q_*$ and $x_{\max}\le1-(m-1)q_*$,
monotonicity of $\Phi$ also gives
\[
 \frac{v_{\max}}{v_{\min}}
 =\frac{\Phi(x_{\max})}{\Phi(x_{\min})}
 \le\frac{\Phi(1-(m-1)q_*)}{\Phi(q_*)}
 =\mathcal R_m(\alpha,\kappa).
\]

To verify attainment as an equilibrium, take exactly $m$ actors,
choose any shares satisfying $x_i\ge q_*$ and $\sum_{i=1}^m x_i=1$,
and fix any $\tau>0$. Set
\begin{equation}
 v_i=\tau\Phi(x_i),\qquad
 b_i=\tau x_i^{1/\alpha},\qquad i=1,\ldots,m.
 \label{eq:concentration-attainment-construction}
\end{equation}
Because $m\ge2$ and $q_*>0$, every $x_i$ lies in $[q_*,1)$,
so the constructed values are positive and finite.
The total score is $\sum_i b_i^\alpha=\tau^\alpha$, and these bids
induce the target shares. Each actor faces positive external score
$Z_i=\tau^\alpha(1-x_i)$.
The relation $v_i=\tau\Phi(x_i)$ is its stationarity condition;
$x_i\ge q_*$ places this stationary response on the global
best-response branch in Theorem~\ref{thm:exact-best-response}.
Thus each $b_i$ is a global best response, including the tie with exit
when $x_i=q_*$. There are no outsiders, so the profile is a PNE.

Taking $x_i=1/m$ attains the HHI lower bound with equal values.
Taking \eqref{eq:concentration-extremal-shares} attains the HHI upper
bound and the value-ratio upper bound simultaneously.
At $mq_*=1$, both constructions give shares $1/m$ and
\mbox{$\mathcal R_m(\alpha,\kappa)=1$}.
\end{proof}

For fixed feasible $m$, the upper envelope satisfies
\[
 \frac{d}{dq_*}\left([1-(m-1)q_*]^2+(m-1)q_*^2\right)
 =2(m-1)(mq_*-1)\le0.
\]
This is a comparison of feasible HHI envelopes, rather than a
comparative static along a particular equilibrium branch.
Because $M(\alpha,\kappa)$ is defined through a floor, positive
participation slack may remain even when $m=M(\alpha,\kappa)$.

\subsection{The Differential Formula on a Strict Fixed Support}
\label{app:concentration-comparative-statics}

Consider a differentiable branch of actual strict PNEs with the same
support $S$, $|S|=m\ge2$. Thus every active share satisfies $x_i>q_*$
and every outsider satisfies $v_j<\tau\Theta$.
Write $\ell_i=\log v_i$ and $g=\log\Phi$, suppressing the branch
parameter $t$ when no confusion arises. Define the positive weights
\[
 \beta_i:=\frac1{g'(x_i)}
 =\frac{\Phi(x_i)}{\Phi'(x_i)}>0,\qquad i\in S.
\]
Appendix~\ref{app:participation} proves $\Phi'(x_i)>0$ on this branch.
All sums in this subsection range over $S$.

Differentiating $\ell_i-\log\tau=g(x_i)$ and using
$\sum_i\dot x_i=0$ gives
\begin{equation}
 \frac{\dot\tau}{\tau}
 =\frac{\sum_i\beta_i\dot\ell_i}{\sum_i\beta_i},
 \qquad
 \dot x_i=\beta_i\left(\dot\ell_i-
       \frac{\sum_j\beta_j\dot\ell_j}{\sum_j\beta_j}\right).
 \label{eq:share-differential}
\end{equation}
The scalar normalization $\sum_i\Psi(v_i/\tau)=1$ is regular:
its derivative with respect to $\log\tau$ is $-\sum_i\beta_i<0$.
The implicit-function theorem therefore gives a local differentiable
branch for differentiable active values, and a smooth branch for smooth
active values. Take outsider values to be fixed or continuous for this
local continuation. Since the actor set is finite, strictness at the
base point ensures that all active and outsider inequalities persist
in a sufficiently small neighborhood.
Theorem~\ref{thm:fixed-support} then makes these normalized profiles
actual PNEs, rather than only stationary candidates.

Differentiating $\operatorname{HHI}=\sum_i x_i^2$ yields
\begin{align*}
 \frac12\frac{d\operatorname{HHI}}{dt}
 &=\sum_i\beta_i x_i\dot\ell_i
 -\frac{(\sum_i\beta_i x_i)(\sum_j\beta_j\dot\ell_j)}
        {\sum_k\beta_k}\\
 &=\frac{\sum_{i<j}\beta_i\beta_j
        (x_i-x_j)(\dot\ell_i-\dot\ell_j)}{\sum_k\beta_k},
\end{align*}
where the second equality follows by expanding the pairwise sum.
Consequently,
\begin{equation}
 \frac{d\operatorname{HHI}}{dt}
 =\frac{2}{\sum_k\beta_k}
  \sum_{i<j}\beta_i\beta_j(x_i-x_j)(\dot\ell_i-\dot\ell_j).
 \label{eq:hhi-differential}
\end{equation}
At an active or outsider indifference boundary, this strict-branch
argument does not supply comparative statics across changing supports.


\subsection{Radial Log-Value Dispersion}
\label{app:radial-dispersion}

\noindent\textbf{Claim (radial log-value dispersion).}
\emph{Fix $\alpha>1$ and $\kappa\in(0,1]$. Let a differentiable
branch of strict PNEs have fixed active support $S$, $|S|=m\ge2$,
on an interval $I\subseteq[0,\infty)$. Suppose its positive finite
active values have the form
\[
 v_i(t)=G e^{tz_i},\qquad G>0,\qquad
 \sum_{i\in S}z_i=0,
\]
with $G$ and the $z_i$ constant. Throughout the branch, assume
$x_i(t)>q_*$ for all $i\in S$ and
$v_j(t)<\tau(t)\Theta$ for all $j\notin S$.
Then HHI is nondecreasing on $I$. If $\mathbf z\ne\mathbf0$, its
derivative is strictly positive at every interior point with $t>0$.
If the branch extends differentiably to $t=0$, its right derivative
there is zero.}

\begin{proof}
Here $\dot\ell_i=z_i$. For $t>0$, the ordering of
$v_i(t)=G e^{tz_i}$ agrees with that of $z_i$, and strict monotonicity
of $\Phi$ makes the ordering of active shares agree as well.
Every summand $(x_i-x_j)(z_i-z_j)$ in
\eqref{eq:hhi-differential} is therefore nonnegative.
If $\mathbf z\ne\mathbf0$, the zero-sum condition makes
$\mathbf z$ nonconstant, so at least one summand is positive.
At $t=0$, all active values and shares are equal, and every pairwise
share difference is zero; the right derivative is thus zero whenever
the differentiable extension exists.
\end{proof}

For the local behavior at symmetry, suppose the branch extends to a
strict PNE at $t=0$. Then $x_i(0)=1/m>q_*$ and all outsider
inequalities remain strict. Put
$\beta_0:=\Phi(1/m)/\Phi'(1/m)>0$.
Equation~\eqref{eq:share-differential} gives
$x_i(t)=1/m+\beta_0 z_i t+o(t)$.
Using the identity
$\operatorname{HHI}(\mathbf x)=1/m+\sum_i(x_i-1/m)^2$ yields
\begin{equation}
 \operatorname{HHI}(\mathbf x(t))
 =\frac1m+\beta_0^2t^2\sum_{i\in S}z_i^2+o(t^2).
 \label{eq:hhi-local-expansion}
\end{equation}
Thus the derivative vanishes at symmetry, while the quadratic
coefficient is positive for every nonconstant radial direction.

More generally, for local perturbations around a strict
symmetric PNE, define the centered log values
$d_i:=\log v_i-m^{-1}\sum_{j\in S}\log v_j$.
On a fixed support, active shares are invariant under
a common rescaling of active values.
By the smoothness established in Appendix D.2,
the local allocation map can therefore be expressed
in terms of $\mathbf{d}$.
Its derivative at symmetry yields
\begin{align*}
x_i&=\frac1m+\beta_0d_i+o(\|\mathbf{d}\|).
\end{align*}
Writing $\sigma_v^2=m^{-1}\sum_{i\in S}d_i^2$,
we obtain
\begin{align*}
\operatorname{HHI}(\mathbf{x})
&=\frac1m+m\beta_0^2\sigma_v^2+o(\sigma_v^2),
\end{align*}
as $\mathbf{d}\to\mathbf{0}$.
This establishes the local expansion for general
value perturbations.

\subsection{Mechanism Parameters and Concentration}
\label{app:parameter-comparative-statics}

Fix a positive finite valuation profile and a
differentiable branch of strict PNEs with unchanged
active support $S$. Write
$g(x;\alpha,\kappa):=\log\Phi_{\alpha,\kappa}(x)$
and $\beta_i:=1/g_x(x_i)>0$.
All sums below range over $S$.

For $p\in\{\alpha,\kappa\}$, differentiating
$\log v_i=\log\tau+g(x_i;\alpha,\kappa)$
and using $\sum_i\partial_p x_i=0$ gives
\begin{align}
\partial_p x_i
&=\beta_i\left[
\frac{\sum_j\beta_jg_p(x_j)}{\sum_j\beta_j}
-g_p(x_i)
\right].
\end{align}
Consequently,
\begin{align}
\frac{\partial\mathrm{HHI}}{\partial p}
&=-\frac{2}{\sum_k\beta_k}
\sum_{i<j}\beta_i\beta_j
(x_i-x_j)\bigl(g_p(x_i)-g_p(x_j)\bigr).
\end{align}

\paragraph{Loser forfeiture.}
Write $f(x):=x[1+\alpha(1-x)]$ and
$D(x):=\kappa+(1-\kappa)f(x)$. Then
\begin{align}
g_\kappa(x)&=\frac{1-f(x)}{D(x)}.
\end{align}
For any two distinct active actors with shares $x>y$,
we have $x+y\leq1$, so
\begin{align}
f(x)-f(y)
&=(x-y)[1+\alpha-\alpha(x+y)]>0.
\end{align}
Hence
\begin{align}
g_\kappa(x)-g_\kappa(y)
&=-\frac{f(x)-f(y)}{D(x)D(y)}<0.
\end{align}

\paragraph{Allocation decisiveness.}
Differentiation with respect to $\alpha$ gives
\begin{align}
g_\alpha(x)
&=\frac{(1-\kappa)x(1-x)}{D(x)}
-\frac{1}{\alpha}-\frac{\log x}{\alpha^2},\\
\partial_x g_\alpha(x)
&=\frac{(1-\kappa)[\kappa(1-x)^2-x^2]}
{D(x)^2}-\frac{1}{\alpha^2x}.
\end{align}
We show that $\partial_x g_\alpha(x)<0$
on the sustainable branch.

For $\kappa=1$ or $x\geq1/2$, this follows
immediately. Otherwise, suppose first that
$1<\alpha\leq4$. Since
\begin{align}
D(x)^2
&\geq4\kappa\alpha(1-\kappa)x(1-x),
\end{align}
we obtain
\begin{align}
\partial_x g_\alpha(x)
&\leq\frac{1-2x}{4\alpha x(1-x)}
-\frac{1}{\alpha^2x}<0.
\end{align}

For $\alpha>4$, Sybil-proofness implies
$\kappa\geq1/(2\alpha-1)$, and therefore
\begin{align}
x\geq q^*
&\geq\frac{\alpha-1}{3\alpha-2}
>\frac{1}{\alpha}.
\end{align}
Moreover, $x\geq q^*$ implies
$\kappa(\alpha-1)(1-x)\leq x$. Thus
\begin{align}
\kappa(1-x)^2-x^2
&\leq\frac{x(1-\alpha x)}{\alpha-1}<0.
\end{align}
Hence $\partial_x g_\alpha(x)<0$ also in this case.

For both parameters, every pairwise term in the
HHI derivative has a nonnegative contribution,
with a strictly positive contribution whenever
the two active shares differ. Consequently,
\begin{align}
\frac{\partial\mathrm{HHI}}{\partial\alpha}&\geq0,
\qquad
\frac{\partial\mathrm{HHI}}{\partial\kappa}\geq0,
\end{align}
with strict inequalities under heterogeneous active
values. These comparisons apply only along feasible
strict fixed-support equilibrium branches, with
one-sided derivatives at parameter-domain boundaries.

\FloatBarrier
\section{Capture and Finite-Market Design}
\label{app:protocol-capture}
\label{app:capture}

Except for the separately identified standard-Tullock endpoint, fix
$\alpha>1$, $\kappa\in(0,1]$, and positive finite values.
We consider single-identity PNEs with active support of size at least
two. In the Sybil-proof region, Corollary~\ref{cor:pure-equilibrium-compression}
also transfers these conclusions to actor-level false-name PNE outcomes.

\subsection{Local Capture and Its Derivative}
\label{app:local-capture}
\begin{proof}[Local-capture part of Proposition~\ref{prop:local-capture}]
For notational convenience, define
$D(x):=\kappa+(1-\kappa)x[1+\alpha(1-x)]$.
An active bid satisfies $b_i=\tau x_i^{1/\alpha}$ and
$v_i=\tau\Phi(x_i)$. Using \eqref{eq:phi-definition},
\[
 \frac{b_i}{v_i}
 =\frac{\alpha x_i(1-x_i)}{D(x_i)},\qquad
 P_i=[\kappa+(1-\kappa)x_i]b_i.
\]
Dividing expected payment by $v_i x_i$ proves
\eqref{eq:local-capture}. Set $A(x)=\kappa+(1-\kappa)x$;
then $D(x)=A(x)+\alpha(1-\kappa)x(1-x)$. The quotient rule gives
\begin{equation}
 \gamma'(x)=-\frac{\alpha\left(A(x)^2+
       \alpha\kappa(1-\kappa)(1-x)^2\right)}{D(x)^2}<0,
 \qquad 0<x<1.
 \label{eq:capture-derivative}
\end{equation}
Here $D(x)>0$, $A(x)>0$, and $1-\kappa\ge0$.
The ordering $v_i>v_j\iff x_i>x_j$ follows from strict monotonicity
of $\Phi$ on the sustainable branch. Higher-value active actors
therefore have lower local capture rates.
\end{proof}

\subsection{Aggregate Capture and Full Capture}
\label{app:full-capture}

\begin{proof}[Full-capture part of Proposition~\ref{prop:local-capture}]
Subtracting the numerator of \eqref{eq:local-capture} from $D(x)$ gives
\[
 D(x)-\alpha(1-x)[\kappa+(1-\kappa)x]
 =[1+\kappa(\alpha-1)]x-\kappa(\alpha-1).
\]
Thus
\begin{equation}
 1-\gamma(x)
 =\frac{[1+\kappa(\alpha-1)](x-q_*)}{D(x)}.
 \label{eq:local-rent-share}
\end{equation}
An active global best response has $x_i\ge q_*$, so
$\gamma(x_i)\le1$, with equality exactly at $x_i=q_*$.
Moreover,
\begin{equation}
 \chi=\sum_{i\in S}\omega_i\gamma(x_i),\qquad
 \omega_i=\frac{v_ix_i}{\sum_{j\in S}v_jx_j}>0,\qquad
 \sum_{i\in S}\omega_i=1.
 \label{eq:capture-weighted-average}
\end{equation}
This positive weighted average equals one exactly when every local
capture rate equals one. All active shares must then equal $q_*$,
forcing $mq_*=1$ and equal active values. Conversely, those shares
give full capture at any PNE with that support.
\end{proof}

For a nonzero single-bid profile, the accounting identity is
\[
 V=R+\sum_{i\in N}U_i(b_i,\mathbf b_{-i};v_i).
\]
At a PNE with at least two active actors, exit gives zero utility,
so all utilities are nonnegative. Payments and allocated value are
positive, hence $0<\chi\le1$.

\paragraph{Aggregate capture bound.}
Write $r=1/\alpha$ and define
\begin{align*}
w(x)
&:=\frac{x^{r-1}[\kappa+(1-\kappa)x]}{1-x}\\
&=\frac{C(x)}{x}(1-x)^{r-1}.
\end{align*}
Since $C(x)/x$ is positive and nondecreasing on
$[q_*,1)$ and $(1-x)^{r-1}$ is strictly increasing,
$w(x)$ is strictly increasing on the sustainable branch.

Using $b_i=\tau x_i^r$ and $v_i=\tau\Phi(x_i)$,
we obtain
\begin{align*}
\frac{R}{\tau}
&=\sum_i x_i(1-x_i)w(x_i),\\
\frac{V}{\tau}
&=\frac{1}{\alpha}\sum_i x_iw(x_i)
 +(1-\kappa)\sum_i x_i^{r+1}.
\end{align*}
Here and below, all sums range over $S$.

By the weighted Chebyshev inequality, using
$\sum_i x_i=1$,
\begin{align*}
\frac{\sum_i x_i^2w(x_i)}
{\sum_i x_iw(x_i)}
&\geq\sum_i x_i^2
=\operatorname{HHI}(\mathbf{x}),
\end{align*}
with strict inequality unless all active shares
are equal. Consequently,
\begin{align*}
\frac{R}{\tau}
&\leq(1-\operatorname{HHI}(\mathbf{x}))
\sum_i x_iw(x_i).
\end{align*}

Moreover, since $x^r$ is increasing,
Chebyshev's inequality gives
$m\sum_i x_i^{r+1}\geq\sum_i x_i^r$.
Hence
\begin{align*}
\frac{R}{\tau}
&=\kappa\sum_i x_i^r
 +(1-\kappa)\sum_i x_i^{r+1}\\
&\leq[1+\kappa(m-1)]\sum_i x_i^{r+1}.
\end{align*}
Combining these inequalities yields
\begin{align*}
\frac{1}{\chi}
=\frac{V}{R}
&\geq\frac{1}
{\alpha(1-\operatorname{HHI}(\mathbf{x}))}
+\frac{1-\kappa}{1+\kappa(m-1)}.
\end{align*}
Taking reciprocals proves the first inequality in
\eqref{eq:aggregate-capture-bound}.
Since the resulting bound is strictly decreasing
in $\operatorname{HHI}(\mathbf{x})$ and
$\operatorname{HHI}(\mathbf{x})\geq1/m$,
it is at most $\gamma(1/m)$.
Both inequalities become equalities exactly when
all active shares are equal, or equivalently,
all active values are equal.

\subsection{Equal-Value Capture and Comparative Statics}

Take exactly $m\ge2$ actors with common value $v>0$ and no outsiders,
and suppose their all-active PNE is feasible. Then $x_i=1/m$ and
$V=v$. Define
\[
 K_m:=\kappa m^2+(1-\kappa)m+\alpha(1-\kappa)(m-1)>0.
\]
The common bid $b_m$ and aggregate revenue satisfy
\[
 \frac{b_m}{v}=\frac{\alpha(m-1)}{K_m},\qquad
 R=[1+\kappa(m-1)]b_m.
\]
Dividing revenue $R$ by $V=v$ gives $\chi_m=\gamma(1/m)$, as defined in 
Proposition~\ref{prop:local-capture}.
Differentiation gives
\begin{align}
 \frac{\partial\chi_m}{\partial\kappa}
 &=\frac{\alpha^2m(m-1)^2}{K_m^2}>0,
 \label{eq:capture-kappa-derivative}\\
 \frac{\partial\chi_m}{\partial\alpha}
 &=\frac{m(m-1)[1+\kappa(m-1)]^2}{K_m^2}>0,
 \label{eq:capture-alpha-derivative}\\
 \frac{\partial\chi_m}{\partial m}
 &=\frac{\alpha\left([1+\kappa(m-1)]^2+
       \alpha\kappa(1-\kappa)(m-1)^2\right)}{K_m^2}>0.
 \label{eq:capture-population-derivative}
\end{align}
The last derivative concerns the continuous extension of the formula.
At fixed parameters, feasible integer populations satisfy $mq_*\le1$;
the intervening real interval is also feasible for this comparison.
Thus any increase between feasible integer populations raises capture
and lowers $\operatorname{HHI}=1/m$.
Parameter derivatives have equilibrium meaning only while the compared
all-active equilibria remain feasible. At parameter-domain endpoints,
use one-sided comparisons.

\subsection{Participation Slack}

The main-text participation slack and its parameter derivatives are
\begin{align*}
 \varepsilon_m
 &=1-\frac{m\kappa(\alpha-1)}{1+\kappa(\alpha-1)},\\
 \frac{\partial\varepsilon_m}{\partial\kappa}
 &=-\frac{m(\alpha-1)}{[1+\kappa(\alpha-1)]^2}<0,
 \qquad
 \frac{\partial\varepsilon_m}{\partial\alpha}
 =-\frac{m\kappa}{[1+\kappa(\alpha-1)]^2}<0.
\end{align*}
For fixed $(\alpha,m)$, combine the first parameter derivative with
\eqref{eq:capture-kappa-derivative} to obtain
\begin{equation}
 \frac{d\chi_m}{d\varepsilon_m}
 =-\frac{\alpha^2(m-1)^2[1+\kappa(\alpha-1)]^2}
 { (\alpha-1)K_m^2}<0.
 \label{eq:capture-slack-derivative}
\end{equation}
This is a fixed-$(\alpha,m)$ comparison over the feasible interval
$0<\kappa\le1$, $\varepsilon_m\ge0$; safety additionally requires
$\kappa\ge\kappa_S(\alpha)$.
Substituting $x=1/m$ and $D(1/m)=K_m/m^2$ in
\eqref{eq:local-rent-share} gives
\begin{equation}
 1-\chi_m
 =\frac{m[1+\kappa(\alpha-1)]}{K_m}\,\varepsilon_m.
 \label{eq:capture-slack-formula}
\end{equation}
Thus full capture occurs exactly at zero slack when
$\kappa=1/[(\alpha-1)(m-1)]$ belongs to the parameter domain.
At fixed $\alpha$ and feasible $m$, minimum-safe forfeiture
$\kappa=\kappa_S(\alpha)$ consequently minimizes capture and maximizes
slack among feasible safe forfeiture choices.

At standard Tullock, $(\alpha,\kappa)=(1,1)$ and $q_*=0$.
The active-bid first-order condition gives
$b_i/v_i=x_i(1-x_i)$, hence $\gamma_i=1-x_i<1$.
No finite nontrivial Tullock PNE therefore has full capture.
For equal values, $K_m=m^2$, $\chi_m^T=(m-1)/m$, and
$\operatorname{HHI}=1/m$. Every finite $m\ge2$ is feasible, giving
$(\chi_m^T,\operatorname{HHI})\to(1,0)$ as $m\to\infty$.
The fixed-$\alpha>1$ derivative
\eqref{eq:capture-slack-derivative} does not describe variation
through this endpoint.

\subsection{Parameters for the Finite-Population Comparison}
\label{app:finite-market-figure}

For an equal-value all-active PNE, put $A_m:=1+\kappa(m-1)$.
Then
\begin{equation}
 \chi_m(\alpha,\kappa)
 =\frac{\alpha(m-1)A_m}{mA_m+\alpha(1-\kappa)(m-1)},
 \qquad \chi_m^T=1-\frac1m.
 \label{eq:figure-symmetric-capture}
\end{equation}
Fix a target slack $\varepsilon\in[0,1]$ and, for each integer
$m\ge3$, choose a minimum-safe design whose actual slack satisfies
$\varepsilon_m=\varepsilon$. Its parameters solve
\begin{equation}
 (\alpha_m-1)\bigl(2^{1/\alpha_m}-1\bigr)
 =\frac{1-\varepsilon}{m-1+\varepsilon},\qquad
 \kappa_m=\kappa_S(\alpha_m)=2^{1/\alpha_m}-1.
 \label{eq:figure-parameter-construction}
\end{equation}
Here $\kappa_S(1)=1$ denotes the continuous extension to Tullock.
The right-hand side belongs to $[0,1/2]$, while the left-hand side
increases from zero at $\alpha_m=1$ to $\log2$ as
$\alpha_m\to\infty$; see Appendix~\ref{app:participation}.
Hence a unique finite solution $\alpha_m\ge1$ exists.
The endpoint $\varepsilon=1$ gives Tullock; for $\varepsilon<1$,
$\alpha_m>1$. The endpoint $\varepsilon=0$ gives the feasible
zero-slack full-capture design.

Panel~(a) of Figure~\ref{fig:capture-comparisons} fixes $m\in\{3,5,10,30,100\}$ and varies the target $\varepsilon=\varepsilon_m$, with squares marking $\varepsilon=0.2$. Panel~(b) fixes the common target $\varepsilon=0.2$ for every integer $m$ from $3$ to $1000$; Table~\ref{tab:finite-market-designs} reports selected points. 
The joint recalibration of $\alpha_m$ and $\kappa_m$ differs from the fixed-$\alpha$ derivative in \eqref{eq:capture-slack-derivative}. All parameter pairs are computed before rounding.

To verify nonnegative capture gain for safe designs, apply weighted
AM--GM:
\[
 1-\frac1{2\alpha}
 =\left(1-\frac1\alpha\right)1+\frac1\alpha\frac12
 \ge2^{-1/\alpha},
 \qquad
 \kappa_S(\alpha)\ge\frac1{2\alpha-1}.
\]
For $\alpha\ge1$, $m\ge2$, and safe $\kappa$, direct subtraction yields
\begin{align*}
 \chi_m-\chi_m^T
 &=\frac{m-1}{mK_m}
 \bigl[\alpha-m+\kappa(m-1)(\alpha(m+1)-m)\bigr]\\
 &\ge\frac{(m-1)(\alpha-1)[(m-1)^2+2\alpha-1]}
 {mK_m(2\alpha-1)}\ge0.
\end{align*}
The coefficient of $\kappa$ in the first line is positive.
Together with $\chi_m\le1$ at the feasible PNE, this proves
$0\le\chi_m-\chi_m^T\le1/m$.

For fixed target $\varepsilon$, expanding
\eqref{eq:figure-parameter-construction} as $m\to\infty$ gives
$\alpha_m=1+(1-\varepsilon)/m+O(m^{-2})$ and
$\kappa_m=1+O(m^{-1})$. Substitution into
\eqref{eq:figure-symmetric-capture} yields
\begin{equation}
 \chi_m=1-\frac{\varepsilon}{m}+O(m^{-2}),\qquad
 \chi_m-\chi_m^T=\frac{1-\varepsilon}{m}+O(m^{-2}).
 \label{eq:figure-gain-asymptotic}
\end{equation}
At $\varepsilon=1$, the gain is identically zero.
For fixed $\varepsilon<1$, the inset therefore shows the gain's
approximately $1/m$ decline, retaining percentage-point units.
The fixed-slack construction is illustrative; it makes no optimality
claim at fixed slack or claim about tolerance to value heterogeneity.

\begin{table}[htbp]
  \centering
  \caption{Minimum-safe parameters and capture for
    selected populations at $\varepsilon_m=0.2$.}
  \label{tab:finite-market-designs}
  \small
  \setlength{\tabcolsep}{4pt}
  \renewcommand{\arraystretch}{1.15}
  \begin{tabular*}{\linewidth}{@{\extracolsep{\fill}}r
    D{.}{.}{1.5} D{.}{.}{1.5}
    D{.}{.}{2.3} D{.}{.}{2.3} D{.}{.}{2.3}@{}}
    \toprule
    & \multicolumn{2}{c}{Parameters}
    & \multicolumn{2}{c}{Capture (\%)} & \\
    \cmidrule(lr){2-3}\cmidrule(lr){4-5}
    \multicolumn{1}{c}{$m$}
    & \multicolumn{1}{c}{$\alpha_m$}
    & \multicolumn{1}{c}{$\kappa_m$}
    & \multicolumn{1}{c}{Tullock}
    & \multicolumn{1}{c}{Minimum-safe}
    & \multicolumn{1}{c}{Gain (pp)} \\
    \midrule
    3 & 1.74633 & 0.48723 & 66.667 & 89.394 & 22.727 \\
    5 & 1.25959 & 0.73377 & 80.000 & 94.336 & 14.336 \\
    10 & 1.09892 & 0.87902 & 90.000 & 97.593 & 7.593 \\
    20 & 1.04423 & 0.94214 & 95.000 & 98.901 & 3.901 \\
    30 & 1.02848 & 0.96198 & 96.667 & 99.290 & 2.623 \\
    50 & 1.01664 & 0.97744 & 98.000 & 99.584 & 1.584 \\
    100 & 1.00816 & 0.98882 & 99.000 & 99.796 & 0.796 \\
    300 & 1.00268 & 0.99629 & 99.667 & 99.933 & 0.266 \\
    1000 & 1.00080 & 0.99889 & 99.900 & 99.980 & 0.080 \\
    \bottomrule
  \end{tabular*}
  \par\smallskip
  \begin{minipage}{\linewidth}
    \footnotesize\raggedright
    \textit{Notes.} All rows use the common target
    $\varepsilon=0.2$, so each design has
    $\varepsilon_m=1-mq_*=\varepsilon$, and
    $\kappa_m=\kappa_S(\alpha_m)=2^{1/\alpha_m}-1$.
    The equal-value all-active PNE has $\operatorname{HHI}=1/m$.
    Gain is $100(\chi_m-\chi_m^T)$ in percentage points.
    Outcomes are computed before rounding.
  \end{minipage}
\end{table}

\FloatBarrier
\section{Standard Tullock Endpoint and Heterogeneous Benchmark}
\label{app:tullock-characterization}
\label{app:tullock-endpoint}

\subsection{Existence for Every Finite Equal-Value Population}

At $(\alpha,\kappa)=(1,1)$, Theorem~\ref{thm:standard-sybil-frontier}
gives Sybil-proofness. Fix $m\geq2$ actors with common finite value
$v>0$, and consider the symmetric bid
\begin{equation}
  b^*:=\frac{v(m-1)}{m^2}.
  \label{eq:tullock-symmetric-bid}
\end{equation}
It is positive, and when all opponents use it their aggregate score
equals their aggregate bid,
\[
  Z_i=B_{-i}=(m-1)b^*=\frac{v(m-1)^2}{m^2}>0.
\]
Define the reduced deviation payoff
\begin{equation}
  f_i(b_i):=u_i(b_i;v,B_{-i})
  =v\frac{b_i}{b_i+B_{-i}}-b_i.
  \label{eq:tullock-deviation-payoff}
\end{equation}
For every $b_i\geq0$,
\begin{equation}
  f_i'(b_i)=\frac{vB_{-i}}{(b_i+B_{-i})^2}-1,
  \qquad
  f_i''(b_i)=-\frac{2vB_{-i}}{(b_i+B_{-i})^3}<0.
  \label{eq:tullock-strict-concavity}
\end{equation}
At $b_i=b^*$, the total bid is $mb^*=v(m-1)/m$, giving
\[
  \frac{vB_{-i}}{(b^*+B_{-i})^2}
  =\frac{v\,[v(m-1)^2/m^2]}{[v(m-1)/m]^2}=1.
\]
Thus $f_i'(b^*)=0$. Strict concavity on the entire feasible interval
makes $b^*$ the unique global best response, including comparison with
exit. There are no outsiders, so the symmetric profile is a PNE with
share $1/m$ and utility
\[
  \frac vm-\frac{v(m-1)}{m^2}=\frac{v}{m^2}>0
\]
for every actor. This proves existence for every finite $m\geq2$.
Corollary~\ref{cor:pure-equilibrium-compression} also makes the
singleton profile a PNE in the false-name game.

\subsection{Uniqueness of the Safe Unbounded-Capacity Endpoint}

For any Sybil-proof mechanism with $\alpha>1$,
Corollary~2 imposes a finite participation ceiling
$M(\alpha,\kappa)$ independently of the value profile.
By Corollary~\ref{cor:pure-equilibrium-compression},
the same restriction holds in the false-name game.
Hence unbounded participation capacity requires
$\alpha=1$, for which Sybil-proofness forces $\kappa=1$.

Conversely, under standard Tullock, the heterogeneous
equilibrium characterization below implies that
an $m$-actor instance admits a full-support PNE
if and only if
\begin{align*}
B=\frac{m-1}{\sum_{i=1}^{m}1/v_i}
&<\min_i v_i.
\end{align*}
At any positive equal-value profile $v_i=v$,
we have $B=v(m-1)/m<v$.
By continuity, this strict inequality persists
throughout an open neighborhood of that profile.
Since this holds for every finite $m\ge2$,
part~(i) of Theorem~\ref{thm:tullock-characterization}
follows.

\paragraph{Identity-partition neutrality.}
At $(1,1)$, any finite portfolio $Y_i$ with nominal sum
$B_i=\sum_k y_{ik}$ has score $B_i$ and expected payment $B_i$.
It therefore has the same allocation and utility as the single bid
$B_i$ against every external score, including the all-zero convention.
A nontrivial nominal split changes score when $\alpha>1$, and at
$\alpha=1$, $\kappa<1$ it strictly reduces expected payment for a
positive bid. Thus this universal neutrality holds only at $(1,1)$;
the boundary calculations appear in Appendix~\ref{app:boundary-cases}.

\subsection{Heterogeneous Standard-Tullock Benchmark}
\label{app:tullock-heterogeneity}

Fix positive finite values at $(\alpha,\kappa)=(1,1)$ and a candidate
active support $S$ of size $m\geq2$. Write
$B=\sum_{i\in S}b_i>0$. The active first-order condition is
$v_i(B-b_i)/B^2=1$, so any PNE on $S$ must satisfy
\begin{equation}
  x_i=1-\frac{B}{v_i}\quad(i\in S),
  \qquad
  B=\frac{m-1}{\sum_{i\in S}1/v_i}.
  \label{eq:tullock-heterogeneous-shares}
\end{equation}
The second identity follows by summing active shares. These formulas,
with $b_i=Bx_i$ for $i\in S$ and zero bids outside $S$, describe a PNE
exactly when
\[
  v_i>B\quad(i\in S),
  \qquad
  v_j\leq B\quad(j\notin S).
\]
The active inequalities give positive shares summing to one, so each
active actor faces positive external bid $B-b_i$. Its reduced payoff
is strictly concave by the same calculation as
\eqref{eq:tullock-strict-concavity}; consequently its first-order
condition gives the unique global best response. An outsider faces
external bid $B$. Its payoff derivative at zero is $v_j/B-1$ and
strictly decreases thereafter. Thus zero is its unique global best
response exactly when $v_j\leq B$, including equality. This proves
both necessity and sufficiency of the support conditions.

Global existence and uniqueness.
The support characterization can equivalently be
expressed through the scalar normalization
\begin{equation}
    \sum_{i\in N}
    \left(1-\frac{B}{v_i}\right)_+=1,
    \label{eq:tullock-global-normalization}
\end{equation}
where $(z)_+:=\max\{z,0\}$.

For any finite set of at least two actors with positive
finite values, the left-hand side is continuous and
strictly decreasing in $B$ on
$(0,\max_{i\in N}v_i)$, with limiting values $|N|$
and $0$, respectively. Hence there exists a unique
positive solution $B_T$.

The corresponding allocation and bids are
\begin{equation}
    x_i^T=\left(1-\frac{B_T}{v_i}\right)_+,
    \qquad
    b_i^T=B_Tx_i^T.
    \label{eq:tullock-global-allocation}
\end{equation}
These satisfy the active and inactive best-response
conditions established above. Thus standard Tullock
admits a unique actor-level PNE outcome for every such
valuation profile.

For a support satisfying these conditions, expansion of
\eqref{eq:tullock-heterogeneous-shares} gives
\[
  \operatorname{HHI}_T
  =m-2B\sum_{i\in S}\frac1{v_i}
      +B^2\sum_{i\in S}\frac1{v_i^2}
  =2-m+\frac{(m-1)^2\sum_{i\in S}1/v_i^2}
                  {(\sum_{i\in S}1/v_i)^2}.
\]
Define the population coefficient of variation of active reciprocal
values by
\[
  CV_{1/v}^2
  :=\frac{m\sum_{i\in S}1/v_i^2}{(\sum_{i\in S}1/v_i)^2}-1.
\]
Substitution yields
\begin{equation}
  \operatorname{HHI}_T
  =\frac1m+\frac{(m-1)^2}{m}CV_{1/v}^2.
  \label{eq:tullock-heterogeneous-hhi}
\end{equation}
Hence nonconstant active values produce a strictly positive
concentration premium even though standard Tullock imposes no positive
minimum sustainable share.

\subsection{Global Concentration Comparison}
\label{app:tullock-concentration}

\paragraph{Sensitivity comparison.}
At standard Tullock,
$\Phi_T(x)=1/(1-x)$, so $\beta_T(x)=1-x$.

For any other Sybil-proof mechanism, write
$r=1/\alpha\in(0,1)$ and define
$h(x):=(1-x)\Phi(x)$.
Differentiation gives
\begin{align}
h'(x)
&=rx^{r-2}\bigl[
-(1-r)\kappa \notag\\
&\qquad +(1-\kappa)(1+\alpha)x(r-x)
\bigr].
\end{align}
Since $x(r-x)\leq r^2/4$, it follows that
\begin{align}
\frac{h'(x)}{rx^{r-2}}
&\leq -(1-r)\kappa
+\frac{(1-\kappa)r(1+r)}{4}.
\end{align}
Weighted AM--GM gives $2^{-r}\leq1-r/2$.
Hence Sybil-proofness implies
$\kappa\geq2^r-1\geq r/(2-r)$, yielding
\begin{align}
\frac{h'(x)}{rx^{r-2}}
&\leq-\frac{r(1-r)^2}{2(2-r)}<0.
\end{align}
Thus $h$ is strictly decreasing.
Since $\Phi'(x)>0$ on the sustainable branch,
$h'(x)<0$ implies
\begin{align}
\beta(x)=\frac{\Phi(x)}{\Phi'(x)}
&>1-x=\beta_T(x),
\qquad x\in[q_*,1).
\end{align}

\paragraph{Global HHI comparison.}
Fix a positive finite value profile and let
$\mathbf{x}$ be a PNE allocation of a non-standard
Sybil-proof mechanism with active support $S$.
Write $\mathbf{y}=\mathbf{x}^{T}$ for the standard
Tullock equilibrium allocation. By the preceding
heterogeneous benchmark,
\begin{align*}
y_i&=\left(1-\frac{B_T}{v_i}\right)_+,
\qquad \sum_{i\in N}y_i=1.
\end{align*}
Define $\delta_i:=y_i-x_i$. Since both allocations
sum to one, $\sum_{i\in N}\delta_i=0$.

We show that whenever $\delta_i>0$ and $\delta_j<0$,
we have $x_i+y_i<x_j+y_j$.
Necessarily $j\in S$.

First suppose $i\in S$. For every $k\in S$,
$v_k=\tau\Phi(x_k)$, and hence
\begin{align*}
\delta_k>0
&\iff \tau h(x_k)>B_T,\\
\delta_k<0
&\iff \tau h(x_k)<B_T.
\end{align*}
Since $h$ is strictly decreasing,
$\delta_i>0$ and $\delta_j<0$ imply $x_i<x_j$.
The monotonicity of $\Phi$ then gives $v_i<v_j$
and hence $y_i\leq y_j$.
Therefore $x_i+y_i<x_j+y_j$.

Now suppose $i\notin S$, so $x_i=0$.
The outsider-entry condition of
Theorem~\ref{thm:fixed-support} and the minimum-share
requirement imply
\begin{align*}
v_i&\leq\tau\Theta,\\
v_j&\geq\tau\Phi(q_*)
=\tau(1-q_*)^r\Theta.
\end{align*}
Consequently, $v_j/v_i\geq(1-q_*)^r$.
Since $\delta_i>0$, we have $y_i>0$.
The standard Tullock allocation formula gives
\begin{align*}
1-y_i
&=\frac{B_T}{v_i}\\
&\geq\frac{v_j}{v_i}(1-y_j)\\
&\geq(1-q_*)^r(1-y_j).
\end{align*}
It follows that
\begin{align*}
y_i-y_j
&\leq[1-(1-q_*)^r](1-y_j)\\
&\leq1-(1-q_*)^r<q_*\leq x_j,
\end{align*}
where the strict inequality follows from $0<r<1$.
Thus $x_i+y_i<x_j+y_j$ also in this case.

If $\mathbf{x}\neq\mathbf{y}$, both positive and
negative components of $\boldsymbol{\delta}$ exist.
Choose $c$ strictly between
$\max_{\delta_i>0}(x_i+y_i)$ and
$\min_{\delta_j<0}(x_j+y_j)$.
Since $\sum_i\delta_i=0$,
\begin{align*}
&\operatorname{HHI}(\mathbf{y})
-\operatorname{HHI}(\mathbf{x})\\
&\quad=\sum_{i\in N}\delta_i(x_i+y_i)\\
&\quad=\sum_{i\in N}\delta_i(x_i+y_i-c)<0.
\end{align*}
Equality holds when $\mathbf{x}=\mathbf{y}$.
For standard Tullock itself, equality follows from
uniqueness of the actor-level equilibrium allocation.
This proves part~(ii) of
Theorem~\ref{thm:tullock-characterization}.
\FloatBarrier

\end{document}